\PassOptionsToPackage{hyperfootnotes=false}{hyperref}
\documentclass[a4paper,fleqn]{cas-sc}
\usepackage[numbers,sort&compress]{natbib}
\usepackage{tabularx}
\usepackage{iftex}
\usepackage{latexml}
\ifPDFTeX
  \usepackage{CJKutf8}
  \newcommand{\namehan}[1]{\begin{CJK*}{UTF8}{gbsn}#1\end{CJK*}}
\else
  \IfFileExists{FandolSong-Regular.otf}
    {\newcommand{\namehanface}{[FandolSong-Regular.otf]}}
    {\newcommand{\namehanface}{SimSun}}
  \makeatletter
  \newcommand{\namehan}[1]{{%
    \font\namehanfont="\namehanface" at \f@size pt\relax
    \namehanfont #1}}
  \makeatother
\fi
\newcolumntype{Y}{>{\raggedright\arraybackslash}X}
\providecommand{\doi}[1]{\href{https://doi.org/#1}{doi:\nolinkurl{#1}}}
\ExplSyntaxOn
\keys_set:nn { stm / mktitle } { nologo=true }
\cs_set:Npn \__first_footerline: {  }
\ExplSyntaxOff
\begin{document}
\shorttitle{Learning closures for wave breaking from sparse observations}
\shortauthors{M. Lou and Z. Dong}
\title[mode=title]{Learning closures for wave breaking from sparse observations in the surf zone}

\iflatexml
  \author[1]{Mingjin Lou (娄铭津)}
\else
  \author[1]{Mingjin Lou}[suffix={(\namehan{娄铭津})}]
\fi
\cormark[1]
\address[1]{Faculty of Engineering, Imperial College London,
  South Kensington Campus, London SW7 2AZ, United Kingdom}
\ead{ml1325@ic.ac.uk}
\ifdefined\orcidauthor
  \orcidauthor{0009-0008-0532-3948}{Mingjin Lou}
\fi

\iflatexml
  \author[2]{Ze Dong (董泽)}
\else
  \author[2]{Ze Dong}[suffix={(\namehan{董泽})}]
\fi
\address[2]{School of Electrical and Electronic Engineering, Nanyang Technological University,
  50 Nanyang Avenue, Singapore 639798}
\ead{DONG0177@e.ntu.edu.sg}
\cortext[1]{Corresponding author}

\begin{abstract}
Wave heights landward of a sandbar depend on both the incident waves and the energy lost as they cross the bar, making these effects difficult to separate using wave height alone. We review observations that distinguish these effects and test breaking models trained on simulated wave heights against field estimates of loss. We evaluate the models using radar observations from three storms at Sylt and Duck and pressure records from six eligible drone hovers at Torrey Pines. With measured peak periods and the initial training suite, the neural correction to the Battjes--Janssen law reduced mean absolute error against landward radar estimates of loss by 0.12--0.15\,kW/m relative to a smooth correction with three coefficients. Its advantage over a 13-coefficient polynomial with interaction terms was below 0.012\,kW/m in every storm. All three 95\% intervals from resampling 12\,h blocks included zero, and changing the training suite reversed the ranking in some storms. A prescribed breaking index that varies with relative depth outperformed the network in both Duck storms. At Torrey Pines, when the measured wave height at the seaward pressure gauge set the boundary, the same index gave the smallest error in the wave energy flux drop between the two gauges and in the flux at the shoreward gauge alone, for both period definitions. These comparisons show how flexible baselines and measured boundary conditions help establish when lower prediction error can be attributed to the breaking law.
\end{abstract}
\maketitle

\section{Introduction}

As waves cross a sandbar, their height in the landward trough depends on how much energy entered the surf zone and how much was lost over the crest. A pressure gauge in the trough records the combined effect. A model can therefore match that gauge by reducing the incident height or by increasing the rate of breaking over the bar. The two adjustments predict different losses when the tide rises and different heights at a second gauge. This ambiguity matters when using a network trained on wave heights to predict dissipation at another beach.

Breaking as waves enter shallow water illustrates this ambiguity in scientific machine learning. A model that averages over wave phase transports energy but does not resolve the overturning and aeration of individual waves. A \emph{closure} supplies the unresolved term, here a rate at which the model removes energy from the field of short waves. Decades of comparisons between parametric closures offer control experiments for any learned replacement. On barred and unbarred beaches, calibrated and uncalibrated models can give measurably different errors, and agreement on wave height can coexist with assumptions about the breaker fraction that field observations can test separately \cite{cRuessink2003,cApotsos2008,mStringari2019}. A network with more adjustable parameters inherits this inference problem.

\begin{figure}[pos=htbp]
\centering
\includegraphics[width=\linewidth]{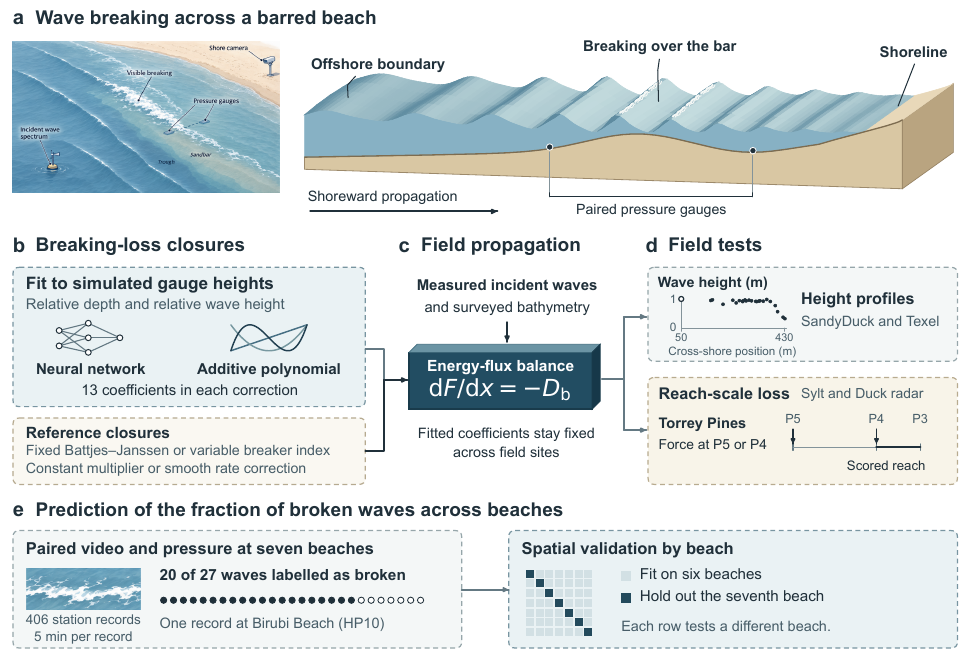}
\caption{Learning and testing surf-zone breaking closures. (a) Schematic observing array and barred beach. (b) The neural network and additive polynomial shown here use the same two inputs and synthetic training heights. The curves illustrate polynomial basis functions. (c) The closure supplies the breaking loss $D_{\mathrm b}$ in the steady, one-dimensional balance for shoreward energy flux $F$, with breaking as the only sink. (d) The SandyDuck profile shows the boundary gauge (open circle) and 23 inshore positions on 13 September 1997 \cite{cChen2024}. The expanded comparison covers landward radar reaches at Sylt and Duck and landward pressure records at Torrey Pines. At Torrey Pines, changing the forcing station preserves the scored reach (heavy line) and pressure windows. (e) Each record covers five minutes at one pressure sensor, with individual waves labelled using video \cite{mStringari2019}. The images in (a) and (e) are schematic illustrations. Filled circles count waves labelled as broken in one Birubi record. Each matrix column represents a beach. The dark square marks the beach excluded from training in that row.}
\label{fig:review-overview}
\end{figure}

The relevant literature spans three scales. At the shoreline, runup studies predict the elevation reached by the moving waterline. Stockdon et al.\ linked extreme runup to offshore waves and foreshore slope \cite{cStockdon2006}. Amini et al.\ compare empirical methods, numerical models and methods based on AI for that endpoint \cite{rRunupReview}. At the scale of coastal engineering, Abouhalima et al.\ survey applications ranging from predicting wave fields to morphological change \cite{rCoastalReview}. At the scale of reduced dynamical systems, Sanderse et al.\ organise learned closures by the physics retained, the role of the solver in training and the influence of discretisation \cite{rSanderse}. We compare these studies through the measurements available to distinguish a change in breaking loss from a plausible error in the incident waves. Fig.~\ref{fig:review-overview} links these observations to field tests of a fitted loss law under new coastal conditions and alternative choices of the forcing boundary.

\section{Representing breaking in shallow water}
\label{sec:coastal}

\subsection{Wave spectra and energy flux across the surf zone}

The sound of surf marks a transfer of energy that is difficult to measure in the water. A pressure recorder on the seabed can resolve wave periods and, with a depth correction, the variance of surface elevation. The work done as a crest overturns, entrains air and drives turbulence does not appear as a separate channel in that record. A nearshore wave model connects the two through a balance law. The distinction matters because a closure inherits the definition of energy used in that balance. A coefficient fitted to loss from the organised wave field has a different meaning from a coefficient fitted to dissipation of turbulent kinetic energy at the bed \cite{cBattjes1978,cChen2024}.

Consider a sea state that changes slowly over a surveyed profile, with $x$ increasing towards the shore. Write $m_0$ for the integral of the variance spectrum of surface elevation over the chosen wave band. Linear wave theory gives $E=\rho g m_0$ for wave energy per unit horizontal area, where $\rho$ is water density and $g$ is gravitational acceleration. The spectral significant height is $H_{m0}=4\sqrt{m_0}$. Some calibration studies report $H_{\rm rms}$, the root mean square height of individual waves. Under a Rayleigh model for heights in a narrow frequency band, $H_{m0}\simeq\sqrt{2}H_{\rm rms}$ \cite{cThornton1983}. The conversion carries a distributional assumption. A comparison across field papers should retain their native height statistic or estimate both statistics from the same time series.

For waves travelling nearly perpendicular to the shoreline in weak currents, linear theory approximates the shoreward energy flux per unit crest length by $F=E C_g$, where $C_g$ is the local group speed. For a directionally spread field one must weight the energy in each frequency and direction by the component of group velocity normal to shore. A change of group speed can increase wave height on a shoaling profile while flux stays constant. When conditions are stationary and uniform along the shore, the balance becomes $\mathrm{d}F/\mathrm{d}x=-D_b$, with $D_b\geq 0$ the loss rate of organised wave energy per unit horizontal area. This version drops wind input, bottom friction, current work and alongshore flux divergence. It also presupposes that net transfers across the chosen spectral limits can be neglected. At a barred beach, Herbers et al.\ used measured bispectra to estimate transfers among frequencies and found that nonlinear transfers explained much of the spectral decay near the dominant waves while losses were concentrated towards the upper end of the spectrum \cite{cHerbers2000}. A learner trained to interpret every decrease within a frequency bin as breaking would assign a loss to a conservative redistribution.

\subsection{Calibration of parametric breaking laws}

Battjes and Janssen \cite{cBattjes1978} modelled individual breakers as bores and represented the sea state by a distribution of wave heights with an upper limit. Their bulk closure can be written in the familiar form
\begin{equation}
 D_b=\frac{\alpha}{4}\rho g\, f_{\rm rep}\,Q_b H_{\max}^{\,2},
 \qquad
 \frac{1-Q_b}{\log Q_b}=-\left(\frac{H_{\rm rms}}{H_{\max}}\right)^2 .
 \label{eq:bjcoastal}
\end{equation}
Here $Q_b$ is the fraction of waves breaking in the model, $H_{\max}$ the limiting wave height, $f_{\rm rep}$ a representative frequency and $\alpha$ a dimensionless scale for the loss from an individual breaker. The implicit equation uses its continuous limiting values at zero and one. The usual limit in shallow water $H_{\max}\simeq\gamma h$ introduces a breaker index $\gamma$ and mean water depth $h$. The original expression for finite water depth also accounts for wavelength \cite{cBattjes1985}. A larger $\alpha$ increases loss at a given state. Changing $\gamma$ changes both the limiting height and the inferred proportion of breakers. A height record can therefore favour different parameter changes according to where the gauge sits relative to breaking onset.

Thornton and Guza \cite{cThornton1983} took a different route to the same bulk balance. Their field array showed that the height distribution of all waves remained close to Rayleigh as waves initially confined to a narrow frequency band shoaled and broke. They combined that distribution with a weighting function for the waves breaking at each location and fitted the strength of bore dissipation. They reported about 9\% root mean square error in shoreward $H_{\rm rms}$ using waves measured in 10\,m depth to drive the model. This result ties the error to a specified offshore observation. It leaves room for different descriptions of breaker occurrence and loss per breaking event to give similar predictions of a second moment. Battjes and Stive \cite{cBattjes1985} subsequently calibrated the Battjes--Janssen family against laboratory and field cases spanning plane and barred profiles. Their fit related the parameter that sets the limiting height to incident steepness and yielded a normalised root mean square error of 6\% on the collection they analysed. The two percentages describe different experiments and normalisations. A model ranking cannot be inferred from their numerical order.

Bars offered a sharper test than a single score over a beach. A wave can break on the seaward bar face, cross a deeper trough and break again near shore. With standard parameter values the Battjes--Janssen model could overpredict wave height in a trough by as much as 60\% in the cases discussed by Ruessink et al.\ \cite{cRuessink2003}. They inferred a spatially varying $\gamma$ from roughly 300 hours at Duck, North Carolina, and related it to relative depth $kh$, where $k$ is local wavenumber. About 1600 hours of further observations at Duck, Egmond and Terschelling supported the revised profile prediction, particularly in the trough. Their inversion is a precedent for learning a constitutive dependence from sparse field variables. It also illustrates how to test one. A comparison with a flexible closure should show errors on the bar face, crest and trough as well as an average across the beach. The distinction will otherwise disappear when a frequently sampled stretch dominates the score.

Apotsos et al.\ \cite{cApotsos2008} tested several bulk models on six barred and unbarred field experiments. Previously calibrated settings gave median root mean square height errors of about 10--20\%. Fitting the breaker parameter separately for each record roughly halved the errors, and the formulation with the smallest error varied across records and experiments. A common empirical relation to offshore height improved predictions in many cases. Fitting each record separately quantifies the improvement available to a model with access to the target profile. It is a useful calibration diagnostic. A forecasting comparison needs the same incident observations, parameter access and target withholding for every method. In particular, a neural model trained at some stations of a storm reserved for testing has access to information that a fixed model driven from offshore lacks unless the classical model can update against those stations as well.

\subsection{Loss of wave energy and transport by rollers}

After breaking begins, the aerated region on the front of the wave can carry momentum and energy shoreward before they are dissipated. A closure that removes energy locally from the organised wave field is compatible with a delayed release of that energy into turbulence. Chen et al.\ \cite{cChen2024} evaluated a Reynolds-averaged Navier--Stokes model for two phases against Duck wave and setup measurements from 1994, 1997 and 2021. Across 211 measured and predicted heights the model's root mean square error was 0.08\,m. They then used the simulated velocity, pressure and air fraction to examine the roller budget. In some modelled conditions only about 70\% of the wave energy ultimately dissipated through breaking first passed to the roller. The gauge comparison tests a model observable against a field measurement. The energy partition comes from the model fields and depends on how they represent the aerated region and turbulence.

This distinction bears directly on what to learn. A positive multiplier on $D_b$ can change the amount of energy removed at a place where the reference model permits breaking. It cannot move energy shoreward as a roller or establish how much appears as turbulence at a particular depth. Even breaking probability and loss per event enter a bulk law as a product. An independent observation of either factor tests a stronger claim than agreement with wave height alone. For a beach where credible forcing and bathymetry have been measured, a defensible initial inference is therefore conditional: a proposed closure predicts the change in energy within the wave band across a specified reach, given the terms retained in the balance. Extending that inference to a turbulent dissipation profile requires another observation operator and another source of evidence.

\section{Field measurements of breaking and energy loss}
\label{sec:observations}

\subsection{Spatial resolution of field measurements}

Two gauges that straddle a breaking reach can constrain the change in wave flux across that reach. They cannot determine whether the loss was distributed evenly or concentrated just shoreward of the bar crest. With only one downstream gauge, even the total loss is ambiguous if the incident flux is uncertain. One practical response is to pair each scientific claim with the measurement that could contradict it. Table~\ref{tab:coastalevidence} gives examples. The incoming spectrum constrains the forcing, the surveyed profile constrains propagation, and observations of foam or roller geometry locate breaking along the transect.

\begin{table}[pos=tb]
\caption{Physical quantities constrained by coastal measurements. Each inference depends on the propagation model and the time and length scales at which the data are compared.}
\label{tab:coastalevidence}
\centering
\small
\begin{tabular}{@{}p{0.22\linewidth}p{0.32\linewidth}p{0.37\linewidth}@{}}
\hline
Measurement & Quantity constrained & Main ambiguity\\
\hline
Offshore spectrum & Incident wave energy, period and direction at the instrument & Propagation from the instrument to the model boundary\\
Pressure array along a transect & Variance in the wave band at gauges and its change between stations & Pressure reconstruction, depth and direction affect flux estimates\\
Roller imagery & Spatial footprint, occurrence and geometry of visible breaking & Conversion from geometry to energy loss requires a model\\
Shoreline runup & Extreme water excursion and the contributions of setup and swash & Multiple propagation and shoreline processes contribute to one endpoint\\
\hline
\end{tabular}
\end{table}

A pressure sensor records pressure at its elevation, with surface fluctuations at higher frequencies generally attenuated more strongly at depth. Bonneton and Lannes \cite{cBonneton2017} compared reconstructions with laboratory and numerical measurements and showed that nonlinear reconstruction can improve the shape of individual steep waves over a linear transfer function. This matters particularly for crest properties. Variance within a specified frequency band may be adequate for a bulk energy comparison, provided the same transfer convention, cutoff and window are documented. Calibration and verification should also use the surveyed sensor elevation and local water depth. An apparent discontinuity in height during a storm can coincide with burial or movement of an instrument. For example, the published Texel field campaign records intervals of repeated burial and reinstallation during rapid profile change \cite{cTexel2024}. Removing suspect bursts after inspecting prediction errors would favour whichever model happens to match the retained data. The field quality flags and survey history supply criteria that can be applied in advance.

Remote measurements provide another test of inferred loss. At Duck, Carini et al.\ \cite{cCarini2015} measured roller lengths in the surf zone from thermal imagery and applied a roller model to estimate dissipated power. Their integrals over the surf zone represented 40--69\% of the incident flux during the cases examined. The imagery supplies observations of where and over what distance the waves broke. The power estimate additionally depends on the roller geometry and dissipation model. A closure trained on pressure records can therefore be tested against the observed position and extent of the breaking region. Comparing its loss rate directly to the imaging estimate requires propagating the assumptions of the retrieval.

Grossmann et al.\ \cite{cGrossmann2026} examined a migrating sandbar at Duck during the DUNEX campaign. They used Doppler radar on shore to estimate roller energy and dissipation every 7.5\,m along a transect, then inferred significant wave heights from the roller observations using an assumed roller slope of 0.1. An offshore buoy provided an independent check at a different depth. The radar transect had no collocated array of in situ wave gauges. For a learner trained against both radar products, an error in the roller retrieval could therefore move both targets together. Agreement with the retrieved wave heights would carry little independent weight as a second test of the retrieved dissipation. The authors instead used surveyed sandbar movement to test the morphological response to the inferred forcing.

\subsection{Public transects, site transfer and shoreline endpoints}

The Duck94 archive \cite{cDuck94} contains 2\,Hz pressure and current records from near the shoreline to approximately 5\,m depth at the US Army Corps of Engineers Field Research Facility. The archive supplies instrument coordinates and points to bathymetric surveys and incident spectra resolved by frequency and direction. Conditions include both onshore and offshore bar migration and a reported range of incident significant wave heights of 0.4--4.0\,m. SandyDuck \cite{cSandyDuck} collected wave and current time series at the same facility during September and October 1997, using five alongshore arrays extending collectively to about 7\,m depth. A researcher can withhold part of a transect normal to shore to test predictions at unseen gauges. Several alongshore arrays also permit a check of the assumed alongshore uniformity, provided their records overlap and their local depths are comparable. A change of campaign at Duck tests transfer in time at one field site. Ruessink's earlier calibration at Duck further means that a published empirical coefficient may already incorporate information about this beach \cite{cRuessink2003}.

The details of pairing measurements with predictions matter. For their Duck comparisons, Chen et al.\ \cite{cChen2024} used profiles surveyed 1--5 days from the selected observation periods, sometimes 10--80\,m to either side of the instrument transect. They reported height over the 0.06--0.30\,Hz band and generated waves using measured offshore spectra. Keeping the same band is necessary for a direct reanalysis of those reported heights. A new experiment can use another band if both data and model are integrated consistently and the consequences for wind waves with short periods are examined. One way to make bathymetric uncertainty visible is to repeat predictions with the neighbouring admissible surveys and report the resulting spread in gauge heights. A discrepancy smaller than the change produced by that substitution is weak evidence for changing a dissipation law.

The SEDMEX data from the sheltered side of Texel, the Netherlands, provide a geographically independent test case \cite{cTexel2024}. They include a dense array of instruments extending offshore, measurements along roughly 3\,km of shoreline, repeated beach surveys and wave observations from buoys in the adjacent tidal channel during part of the campaign. The channel buoy began on 25 September 2021, so an experiment that requires that boundary cannot silently include earlier records. The authors observed waves with short periods generated in the basin during onshore winds and appreciable alongshore currents. A model that follows waves along one transect and assumes nearly normal incidence has a different domain of validity there from the exposed Atlantic coast at Duck. A test across sites must specify acceptable approach directions, current strength, coexisting wind forcing and overlapping sensors before examining its errors. It must also report which conditions these filters remove. If no useful breaking cases meet the assumptions and data needed at the boundary, the appropriate result is a documented coverage limit. A Dutch beach name alone does not make the site a suitable external test.

The US Geological Survey's Data Series 602 \cite{cStockdon2011} answers a different coastal question. Its tables combine ten experiments at six beaches and contain significant wave height in deep water, peak period, foreshore slope, setup, incident and infragravity swash, and the runup elevation exceeded by two percent of the individual runup maxima. Stockdon et al.\ \cite{cStockdon2006} related that shoreline statistic to incident conditions and slope. The table supplies no record along a transect of the flux in the incident wave band through the breaking region. A model may improve runup accuracy through its estimate of setup or swash even if its spatial distribution of breaking loss is wrong. The archived slope warrants particular care in forecasting: the compilers computed it over a surveyed part of the foreshore selected using observed setup and swash variability \cite{cStockdon2011}. Finally, these are the field experiments used to develop the published formula. Withholding one of the beaches when fitting a new correction tests how well that correction travels between beaches, conditional on the inherited formula. A prospective comparison of both predictors requires a separately collected site or event and slope information obtainable at prediction time.

\section{Learning targets for models of the surf zone}
\label{sec:learning}

A camera can locate the crest of a breaking wave, an array of gauges can record the decay of wave height across a bar, and a time series of the moving waterline can yield a runup statistic for a whole sea state. Each supplies a different target for a neural network. The choice determines how much of the energy budget the resulting model can be tested against. Table~\ref{tab:learning-evidence} follows the target from an observable event to an internal model term. The distinction matters most when the incoming waves are imperfectly known.

Early work by Lee et al.\ used a feedforward network with three layers to estimate breaker conditions for sand and gravel beds from offshore wave properties and bed characteristics \cite{mLee2008}.

\begin{table}[pos=htbp]
\centering
\caption{Evidence for different learning targets. Each row specifies what supplied the reference against which a prediction was judged. The last column identifies a quantity that would require additional evidence.}
\label{tab:learning-evidence}
\small
\begin{tabularx}{\linewidth}{@{}>{\raggedright\arraybackslash}p{0.22\linewidth}YY@{}}
\hline
Target & Reference in a published test & Further evidence needed for closure inference\\
\hline
Height at breaking \cite{mDuong2023} & Breaker heights from laboratory experiments on several bed geometries & Energy lost before and after the break point\\
Breaking events \cite{mSaez2021,mSaez2026} & Reference detections or local annotations of coastal images & Energy lost per detected event and the error in this conversion\\
Spatial wave field \cite{mWang2022} & Withheld wave heights over the same laboratory shoal & Transfer of a fitted source term to different forcing or depth\\
Envelope correction \cite{mEeltink2022,mLiu2026} & Flume records or simulated wave envelopes with spatial and temporal structure & An averaging rule linking the correction to energy dissipation as waves break in shallow water\\
Variable breaker index \cite{mSeyedalipour2026} & An inversion of the energy balance, followed by tests inside a spectral wave model & Robustness of the inverse estimate to uncertainty in the incident flux\\
\hline
\end{tabularx}
\end{table}

\subsection{Breaker detection and estimates of energy loss}

Duong et al.\ assembled 1120 observations from 53 laboratory experiments and compared neural regressions for breaker height with 36 existing formulae \cite{mDuong2023}. The collection covered plane, stepped, barred and movable beds. Their best network reduced the reported root mean square relative error by 3.2--5.9\% against the three strongest existing formulae. Breaker depth was among the inputs they considered. A regression evaluated with measured depth at the break point answers a different operational question from one that must locate that point along an unfamiliar profile. Even a perfectly located crest of known height leaves open how the remaining wave train decays after breaking.

A second line of work extracts observations that would otherwise require an operator to watch hours of video. S\'aez et al.\ trained a U-Net on labels from a procedure that combines measurements from several sensors. It matched nearly 71\% of the breaking instances identified by that procedure. The authors also found examples in which visual inspection supported the network's detections over those from the reference procedure \cite{mSaez2021}. Agreement with another detector thus has a different meaning from the proportion of all physical events recovered. Their later study adapted a detector trained at Duck to coastal scenes in Chile and France using transfer learning and human annotation. Reported detection accuracies were 80--90\% depending on site \cite{mSaez2026}. Local labels formed part of the adaptation. A method transferred to a new beach with such labels has access to information unavailable to a forecast issued before that beach has been instrumented.

Breaker detections provide a reference for the probability of breaking. Stringari and Power combined video and measurements made in the water for more than 330\,000 waves on seven Australian beaches. Three formulations for the fraction of broken waves had errors of order 40\% in their comparison. In their modified Thornton--Guza formulation, a Weibull distribution and a revised weighting exponent brought errors to order 10\% \cite{mStringari2019}. This tests an internal assumption of a breaking model that error in wave height alone cannot isolate. The energy loss assigned to each individual breaker remains an assumption. D\'iaz et al.\ estimated roller geometry from remote sensing and used a roller model to translate that geometry into dissipation. In the absence of a directly measured dissipation map, they compared the result with a numerical model \cite{mDiaz2018}. The intermediate product, a map of roller position and extent, can be retained as an observation in its own right. A closure that puts the principal breaking region on the wrong side of a bar can then fail a spatial test even when its integrated loss is plausible. A comparison in units of power per unit area additionally inherits the roller model's assumptions.

\subsection{Reconstructing wave heights and predicting runup}

Wang et al.\ studied the reconstruction of spatial wave fields with nearshore wave networks constrained by dispersion and energy balance \cite{mWang2022}. One laboratory case involved directional waves interacting with a circular shoal. The authors used 31 of 126 locations with wave height measurements for training. At test locations they reported $R^2=0.851$ for root mean square wave height with the physical constraints and $0.43$ for a network trained on measurements alone. The network reproduced the focusing of energy over the shoal and defocusing along adjacent transects. This is a particularly informative comparison because the network constrained by physics and the network trained solely on observations used the same spatial observations. The locations reserved for testing belong to the same experiment. The score therefore measures spatial reconstruction conditional on knowledge of that wave field. A mobile gauge that sampled 31 locations at one beach could support a similar task without observing how the responsible source term responds at the next beach.

The geographical scale can be much larger when the target is predicting nearshore waves from offshore conditions. Lin et al.\ combined a deep surrogate with a residual correction estimated from observations and reported $R^2$ above 0.90 against UK buoy observations, with further tests at buoys in other regions \cite{mLin2026}. Such results are evidence for the prediction of nearshore wave conditions. Errors in the incoming sea state, the propagation model and the local representation of the seabed can all contribute to the residual at a buoy. The buoy score by itself does not apportion their contributions. An analogous separation arises at the shoreline. Beuzen et al.\ used 8328 hourly observations from a lidar at Narrabeen Beach to develop a Gaussian process model for runup. At that beach its test root mean square error was 0.18\,m \cite{mBeuzen2019}. Their prediction intervals were useful for driving a model of dune erosion. Reconstructing where an offshore wave lost energy would require measurements farther seaward. An accurate record at the shoreline can have substantial forecasting value even when the mechanism responsible for energy loss remains uncertain.

\subsection{Learned terms in equations for wave evolution}

Two studies in deep water illustrate what changes when breaking is learned within an evolution model. Eeltink et al.\ propagated a wave envelope computed without breaking and used a recurrent network to correct its predicted evolution over a finite distance \cite{mEeltink2022}. Their measurements included modulated waves and focusing groups in a Marseille tank and random irregular waves in Sydney. The authors also tested the trained model on focused breaking waves in a larger tank in Shanghai. Thus even with spatially separated gauges, an interval correction could improve a prediction for a new facility. It covers everything that happened between the two observation positions. If two groups arrive with similar attenuated spectra, the measurements need not distinguish how rapidly each group changed along that interval.

Liu et al.\ altered both the placement of the correction and its supervision. A convolutional recurrent network modified the complex envelope at each time step of a modified nonlinear Schr\"odinger solver. Reynolds-averaged Navier--Stokes simulations that resolve the evolution in time supplied the training fields. The authors trained on focused wave groups and examined other wave types and laboratory records. They checked quantities derived from spectra and surface elevations beyond the envelope mismatch used for training \cite{mLiu2026}. Sampling a simulated field densely can constrain when the correction acts, and retaining the complex envelope permits tests on reconstructed surface elevation. The simulations also specify a particular reference model for breaking. Their unresolved turbulence, along with numerical errors in the envelope solver, sets a limit on the physical interpretation of the correction. The experiments concern unidirectional waves in deep water. A balance averaged over wave phase in the surf zone has different state variables, a changing water depth and an energy loss averaged over many waves. Transferring this result would require deciding what is averaged, providing inputs available at the coast, and then testing the resulting source term with coastal observations.

Breaking in shallow water has its own precedent for learning a source parameter from wave transformation. Seyedalipour et al.\ inferred values of the breaker index with an energy balance using laboratory spectra and observations from the Duck94 field campaign, then expressed the index in terms of local wave steepness and relative depth \cite{mSeyedalipour2026}. The published study tested the relation inside SWAN against further laboratory and field data. Its explicit formula offers a comparator for a neural closure using the same local predictors. Either can describe variation in the index without fitting a new coefficient at each deployment. Duck94 contributed to the published calibration. Evaluating the formula on that campaign is informative about performance there, while an assessment of geographical transfer needs to document exposure for every comparator. A second issue concerns the inferred index itself. It is the index required to reconcile a model balance with observations under the study's assumptions. Error in the estimated flux gradient can enter that value before any network sees a training label.

\subsection{Sparse inverse modelling with an uncertain driver}

General work on differentiable simulation explains both the attraction of learning a closure inside a solver and the difficulties of interpreting it. Um et al.\ trained corrections with the solver unrolled through multiple steps. Across their numerical PDE examples, allowing a correction to encounter states produced by its earlier predictions improved rollout accuracy relative to training with precomputed states \cite{mUm2020}. A solver marching towards shore has the same feedback because the correction applied near the outer bar determines the wave height presented to the network farther shoreward. Xu and Darve differentiated discrete solvers, including implicit schemes, to infer unknown relations from partial observations. Their experiments showed advantages over enforcing constraints through a penalty in relatively stiff inverse problems \cite{mXu2022}. The derivatives answer how a gauge prediction changes under a particular perturbation. They can be computed accurately even when two different perturbations have indistinguishable effects at all available gauges.

Coastal applications already make use of these derivatives. In their AegirJAX preprint, Cardoso-Bihlo and Bihlo demonstrated a neural correction to dispersive propagation and separate inversions for bathymetry and landslide kinematics from downstream signals \cite{mCardoso2026}. The examples show how to propagate sensor losses through a solver that integrates over depth and retains departures from hydrostatic pressure. Joint estimation of breaking and offshore forcing from field gauges introduces other unknowns. At Mallipo Beach, Kim et al.\ obtained incident wave height independently, calibrated breaker parameters against breaker lines identified in video and checked an inferred depth field against a survey \cite{mKim2026}. Each source of evidence addressed a different quantity. If the same few measured heights had to constrain incident forcing, locate the main dissipation and validate the recovered field, the evaluation would lose these independent checks.

The statistical difficulty persists even if numerical forecasts can be differentiated exactly. Brynjarsd\'ottir and O'Hagan demonstrated how discrepancy between a simulator and the physical system can bias calibration, and how prior knowledge of the discrepancy affects inference about physical parameters \cite{rDiscrepancy}. Systematically overestimating the incident wave height can lead a calibration to assign too much loss to breaking. Allowing a separate boundary correction for each sea state changes the problem again. Zhang et al.\ already formulated joint inference for parameters specific to each system and a shared neural closure in a hierarchical model. Their preprint tested the method on a nonlinear system with mass and damping, Darcy flow and a generalised Burgers equation, using marginal likelihood to fit the closure and adaptive surrogates to reduce repeated solver evaluations \cite{mZhang2026}. Its coastal analogue would pool information on the closure across sea states while allowing each to have its own incident conditions. A shared model can learn from repeated events only to the extent that their observations constrain different combinations of the unknowns, or that an independently supported boundary model supplies the missing information. Changes in tide or incident wave period can shift the breaking region relative to the gauges. A field campaign can therefore sample several observation geometries without moving any instruments.

\section{Identifiability of dissipation under uncertain forcing}
\label{sec:identification}

Take a short interval during which the energy balance can be approximated along a single transect, with waves travelling shoreward. Write the incident flux as \(F_0\), take \(x\) to increase shoreward, and for this calculation suppose breaking is the only sink. An instrument at \(x_i\) can at best determine
\begin{equation}
 F(x_i)=F_0-\int_0^{x_i} D(x)\,\mathrm{d}x .
 \label{eq:intflux}
\end{equation}
Even a perfect estimate of \(F(x_i)\) permits an increase in \(F_0\) accompanied by the same increase in accumulated loss. Subtracting the fluxes at two gauges gives the loss integrated between them, even when the incident flux is unknown. Rearranging that loss within the interval leaves both endpoint fluxes unchanged. A law shared across events restricts the admissible rearrangements, provided successive tides, profiles or wave conditions excite different parts of the law. The number of records alone says little about whether they do so.

\subsection{Gauge spacing and integrated energy loss}
\begin{figure}[pos=htbp]
\centering
\includegraphics[width=\linewidth]{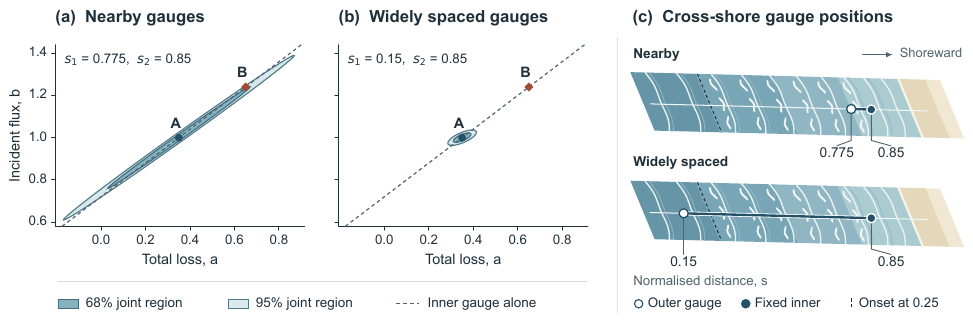}
\caption{Joint confidence regions for total loss \(a\) and incident flux \(b\) in the two-gauge example of Eq.~\eqref{eq:toy}. (a, b) Budget A gives the central readings. Shading marks the 68\% and 95\% joint regions for independent Gaussian flux errors with standard deviation \(0.015F_\ast\) at each gauge. In both plots the dashed line marks budgets that match the inner reading exactly. Budget B lies inside the 95\% region for the nearby gauges (a) and outside it for the widely spaced gauges (b). Both plots use the same scales. (c) Schematic gauge positions along the normalised shoreward transect. The inner gauge stays at \(s=0.85\). Moving the outer gauge to \(s=0.15\) places it seaward of the breaking onset at \(s=0.25\).}
\label{fig:gauges}
\end{figure}

Let \(s=x/L\) be distance along a transect of length \(L\), and measure flux relative to a fixed reference \(F_\ast\). Suppose breaking begins at \(s=0.25\), then removes energy at a constant rate per unit distance through \(s=1\). Write \(q(s)=\max(0,s-0.25)/0.75\) for the fraction of this interval traversed. With incident flux \(b=F_0/F_\ast\) and total nondimensional loss \(a\), the model gives
\begin{equation}
 f(s)=F(s)/F_\ast=b-aq(s),\qquad 0\leq s\leq1 .
 \label{eq:toy}
\end{equation}
Budgets A and B in Fig.~\ref{fig:gauges}(a,b) have \((b,a)=(1.00,0.35)\) and \((1.24,0.65)\), respectively. Both give \(f=0.72\) at the inner gauge, \(s=0.85\). Their predicted readings differ by 0.240 at the seaward gauge before breaking begins (\(s=0.15\)) and by 0.030 at the candidate outer gauge nearer the inner gauge (\(s=0.775\)). Fig.~\ref{fig:gauges}(c) locates both pairs relative to the onset of breaking. When period, direction and local depth are fixed and linear theory applies over a narrow range of frequencies, equal flux also implies equal significant wave height at that location.

For independent Gaussian flux errors with common variance \(\sigma^2\), the two sensitivity columns for \(b\) and \(a\) are \((1,1)^\mathsf{T}\) and \((-q_1,-q_2)^\mathsf{T}\), where \(q_i=q(s_i)\). Fitting \(b\) removes the mean component of the second column. The remaining local information for \(a\) is
\begin{equation}
 \mathcal I_{a\mid b}=\frac{(q_2-q_1)^2}{2\sigma^2}.
 \label{eq:gain}
\end{equation}
For a pair at 0.15 and 0.85, \(\sigma^2\mathcal I_{a\mid b}=0.32\). Moving the outer gauge to 0.775 reduces this value to 0.005, a factor of 64 with exactly the same number of readings. Because the standard error scales with the inverse square root of the information, the wider pair reduces it by a factor of eight, from 0.212 in Fig.~\ref{fig:gauges}(a) to 0.027 in Fig.~\ref{fig:gauges}(b). The regions come from the linear model without imposing a lower bound on the estimate of loss. The calculation assumes a known onset and a fixed shape for the sink. An uncertain onset adds another unknown. A second gauge also has a different value if the offshore forcing has already been measured accurately. Thus the example specifies the sensor noise and the unknowns as well as the sensor positions.

Eqs.~\eqref{eq:toy}--\eqref{eq:gain} relate the change in gauge spacing to uncertainty in total loss for this prescribed breaking profile.

\subsection{Sensitivity of a learned closure to offshore forcing}
For event \(e\), let \(G_e(\theta,u_e)\) predict the observed quantities at their actual locations. Here \(\theta\) specifies a shared closure and \(u_e\) specifies forcing for each event, for example a multiplicative bias in offshore wave height. Let \(\Sigma_e\) be a positive definite covariance for observation errors. Linearising the whitened predictions gives \(J_{\theta,e}=\Sigma_e^{-1/2}\partial_\theta G_e\) and \(J_{u,e}=\Sigma_e^{-1/2}\partial_{u_e}G_e\). For unconstrained forcing for each event, the component of a closure perturbation that survives an optimal local refit of the forcing is
\begin{equation}
 (\mathbf I-P_{u,e})J_{\theta,e}\,\delta\theta,\qquad
 P_{u,e}=J_{u,e}J_{u,e}^{+},
 \label{eq:projection}
\end{equation}
where \(+\) denotes the Moore--Penrose inverse. Least squares removes the closest vector in the column space of \(J_{u,e}\). A perturbation parallel to that space can be cancelled to first order. With an independent boundary observation of finite precision, its residual and uncertainty can be added as further rows of the whitened observation model. With shared calibration errors across events, the relevant projection uses the stacked Jacobian and the common error parameters. Treating those errors as independent would exaggerate the gain from repeated storms.

In a neural closure, two sets of weights can represent the same function. A small singular value in weight space alone is therefore hard to interpret. A diagnostic in physical units is to perturb the predicted dissipation over a physically specified range of relative depths and examine the observable response before and after refitting the forcing. For a scalar contrast, one can fix its value, optimise the nuisance quantities again and plot the profile loss. Profile likelihood has long been used to design measurements in partially observed dynamical systems \cite{rRaue}. It also reveals when a local quadratic approximation fails near a bound or a moving breakpoint. The identifiable quantity may be an integral over the entire outer surf zone. Reporting that integral with uncertainty can be more informative than plotting a smooth, seemingly precise pointwise correction.

At Torrey Pines we test the practical consequence of this projection by scoring the same pressure windows with two measured boundaries (Section~\ref{sec:torrey}). Moving the boundary fixes the incoming height at a different location and changes the distance over which the law is tested. The projection itself is a local calculation for the chosen model and observation operator. A wrong bathymetry, a biased pressure transfer or a neglected alongshore flux can rotate the calculated sensitivity directions. If the estimator allows only offshore forcing and breaking to move, it will assign any explainable part of those errors to one of the two. Calibration with an imperfect physical model can yield overconfident parameter estimates, and assumptions about discrepancy determine which physical interpretation remains credible \cite{rDiscrepancy}. In the surf zone, complementary observations of breaker occurrence, currents or bathymetry give these assumptions a physical test.

\section{Validation of wave height, breaking fraction and energy loss}
\label{sec:validation}

We evaluated wave propagation and breaker occurrence separately. For propagation we fitted the breaking rate to simulated heights, then held its coefficients fixed across field sites. The field targets were heights, radar estimates of loss or flux differences inferred from pressure and lidar. For breaker occurrence we trained a separate model on video labels and pressure measurements and withheld one beach at a time. The primary propagation comparisons use fixed BJ, the smooth correction and the neural correction. The seven-model comparison covers the landward radar reaches and the full records of landward pressure at Torrey Pines. The two Duck storms share instruments and bathymetry, and the seven hovers at Torrey Pines cover two field days.

\subsection{Recovery of a prescribed dissipation law}

For normally incident waves we marched \(F=\rho g H_{m0}^2 C_g/16\) shoreward over positive water depths, with breaking as the only sink. Here \(C_g\) is the linear group speed at the representative period. We used the maximum height in shallow water \(\gamma h\) with \(\gamma=0.73\). The physical breaking fraction \(Q_b\) solves \((1-Q_b)/[-\log Q_b]=(H_{\rm rms}/\gamma h)^2\) when the squared ratio lies between zero and one and saturates at one above it. The reference loss is \(D_{\rm BJ}=(\rho g/4T)Q_b(\gamma h)^2\). A smooth correction with three parameters and a network with three hidden tanh units and 13 parameters both modify this rate by a positive factor,
\begin{equation}
D_{\theta}=D_{\rm BJ}\exp\!\big[1.1\tanh f_\theta(kh,H_{\rm rms}/h)\big].
\label{eq:closure}
\end{equation}
The smooth model takes \(f_\theta\) affine in the two scaled inputs. In the network the linear output combines the hidden units. Each model sees its own propagated height as it advances. Both preserve the zeros of the reference loss. Two further controls distinguish a change in the overall rate from a change in the maximum breaking height. One fits a single constant multiplier on the synthetic waves. The other prescribes \(\gamma=0.29+0.76\min(0.75,\max(0.25,kh))\) and retains \(H_{\max}=\gamma h\). This is a clipped implementation of the relative depth relation motivated by Ruessink et al.\ \cite{cRuessink2003}. The clipping and the shallow water expression for maximum height are choices in this benchmark. The underlying empirical relation was developed in part from earlier observations at Duck.

We used three independently generated suites of sea states. Each contained 72 training events, 24 events for model selection, 48 test events over plane profiles or profiles with one bar, and 48 test events over double bars absent from training. In the first world the fixed law was exact. In the second, the prescribed log dissipation multiplier was the sum of two hyperbolic tangents, one for each local input. The neural model also uses hyperbolic tangents, and an additive function can represent the two contributions separately. The offshore height had a 10\% relative measurement error and each wave gauge had independent Gaussian noise with a 2.5\,cm standard deviation. Three inner positions supplied training targets. A specified outer gauge could update the incident height using weights proportional to the inverse variance after a linear shoaling correction. Four other positions supplied the test errors. We selected regularisation on validation events, then froze the parameters. The original field and flume comparisons used the first training suite (seed 17), chosen in advance.

To check whether the landward rankings depended on the choice of model or training suite, we added two polynomial controls after the original field analysis. The additive model sums two functions, one of each scaled input, and a constant. Each function uses Chebyshev polynomials of degrees one through six evaluated at \(u=z/\sqrt{1+z^2}\), giving 13 coefficients in total. The second polynomial replaces four high degree terms with four products between the inputs (Appendix~\ref{app:validation}). The network and both polynomials share the inputs, output bound, propagation solver, training observations and two candidate regularisation strengths. Each selects its penalty on synthetic validation heights. We repeated the field predictions with all three training suites (17, 37 and 73), using the same field hours and no field calibration. The suites change both the simulated observations and the network initialisation.

With the perturbed law, adding the outer gauge at test time reduced neural mean absolute error (MAE) from 4.48 to 2.26\,cm with the same weights, fitted with the gauge available. With the gauge, the smooth model gave 2.52\,cm and fixed BJ 10.73\,cm. The network's advantage over the smooth correction was 2.6\,mm (paired 95\% interval from resampling events 1.6--3.7\,mm, conditional on the fitted weights). Generating the test observations at a finer resolution while retaining the original inverse grid reduced the difference to 2.35\,mm. The mean absolute error in the breaking loss integrated over a segment was 439, 109 and 72\,W per metre of wave crest for fixed, smooth and neural models, respectively. When the fixed law generated the waves, the corresponding loss errors were 48, 53 and 63\,W per metre, and all three height errors lay between 2.19 and 2.22\,cm. Over the three suites, the additive polynomial gave mean height errors of 2.24\,cm on the original test profiles and 2.27\,cm on the withheld double bars. The polynomial with interactions gave 2.24 and 2.31\,cm, and the network gave 2.26 and 2.35\,cm. The generator and inverse solver both propagate waves along one transect. This common structure helps explain why the synthetic losses can be scored this precisely.

\subsection{Predictions of wave height at SandyDuck and Texel}

The SandyDuck observations in Chen et al.~\cite{cChen2024} provide a check on boundary placement. We used their 13 September 1997 12:00 transect, with 23 unique wet positions held out after reserving the outer station. The incident period from the largest archived forcing component was 11.57\,s. With the tabled incident height of 0.86\,m applied at the start of our truncated transect, fixed and neural MAEs were 5.23 and 12.19\,cm. Prescribing the height measured at the outer station of 1.056\,m there gave 16.89 and 26.95\,cm. The source reports offshore forcing in about 5 m of water. The archive does not establish that the 0.86 m value and the pressure reading correspond to the same instrument and processing window. Neither the gauges within the transect nor the two boundary choices constitute repeated events. The published forcing and gauge archive~\cite{cChenArchive} permits each comparison to be reconstructed.

The SEDMEX campaign on the sheltered coast of Texel supplied a further test across tidal cycles \cite{cTexel2024}. We matched the original wave records~\cite{cSedmexHydro} of ten minutes each from six standalone pressure instruments by timestamp. The seaward instrument supplied spectral significant height, energy period and water level. The five interior heights were withheld. We used the bed elevations~\cite{cSedmexSurvey} at the six instruments, sampled over the same intervals, to interpolate the transect. Predictions for a given interval therefore condition on known geometry and boundary state. We identified cycles between successive low waters and required common wet observations in both halves. Cycles touching the date of the previously examined example were ineligible. Of 54 intervals between consecutive low waters, 34 met the criteria. They contributed 1,365 simultaneous records of ten minutes each, or 6,825 interior heights, in five contiguous runs. Missing wet measurements limit coverage within each tide, especially near the shoreline. Only 15 of the 1,365 incident energy periods lay within the 5--11\,s range used for synthetic training.

\begin{table}[pos=htbp]
\centering
\caption{Propagation errors under a common incident condition. The height columns give MAE in centimetres. The last column gives MAE in percentage points for the observed fraction of breakers. Each Texel tide and each Delft forcing condition receives equal weight within its respective column.}
\label{tab:propagation}
\begin{tabular}{@{}lrrr@{}}
\toprule
Model & Texel height & Delft height & Delft fraction\\
\midrule
Fixed BJ & 2.20 & 1.49 & 16.79\\
Smooth correction & 2.11 & 1.64 & 14.48\\
Neural correction & 2.18 & 1.62 & 14.36\\
Constant outer height & 2.40 & 4.98 & 10.60\\
\bottomrule
\end{tabular}
\end{table}

We first averaged absolute errors across the five sites and eligible records in each cycle, then gave the cycles equal weight. The smooth correction had the lowest MAE (Table~\ref{tab:propagation}). The neural closure gained 0.25\,mm over fixed BJ by this criterion but increased the root mean square error from 4.28 to 4.37\,cm. For the smooth model it was 4.19\,cm. A subsequent check retained only records with every pressure port submerged under both local and common estimates of water level. Across the remaining 1,317 records and all 34 tides the smooth model still gave the lowest MAE. The neural and fixed RMSEs changed to 3.69 and 3.74\,cm, reversing their order. A paired block bootstrap within the five observed runs estimated that the neural MAE exceeded the smooth MAE by 0.67\,mm (95\% interval 0.42--0.98\,mm), conditional on this campaign and the fitted models. The smooth correction still had the lowest MAE when we used the nearest survey in date, including surveys after the observations, or the smoothed peak period. The survey sensitivity is a retrospective comparison. One sheltered deployment establishes the scale of the differences under these conditions. It offers limited information about another coast or storm climate.

\begin{figure}[pos=htbp]
\centering
\includegraphics[width=\linewidth]{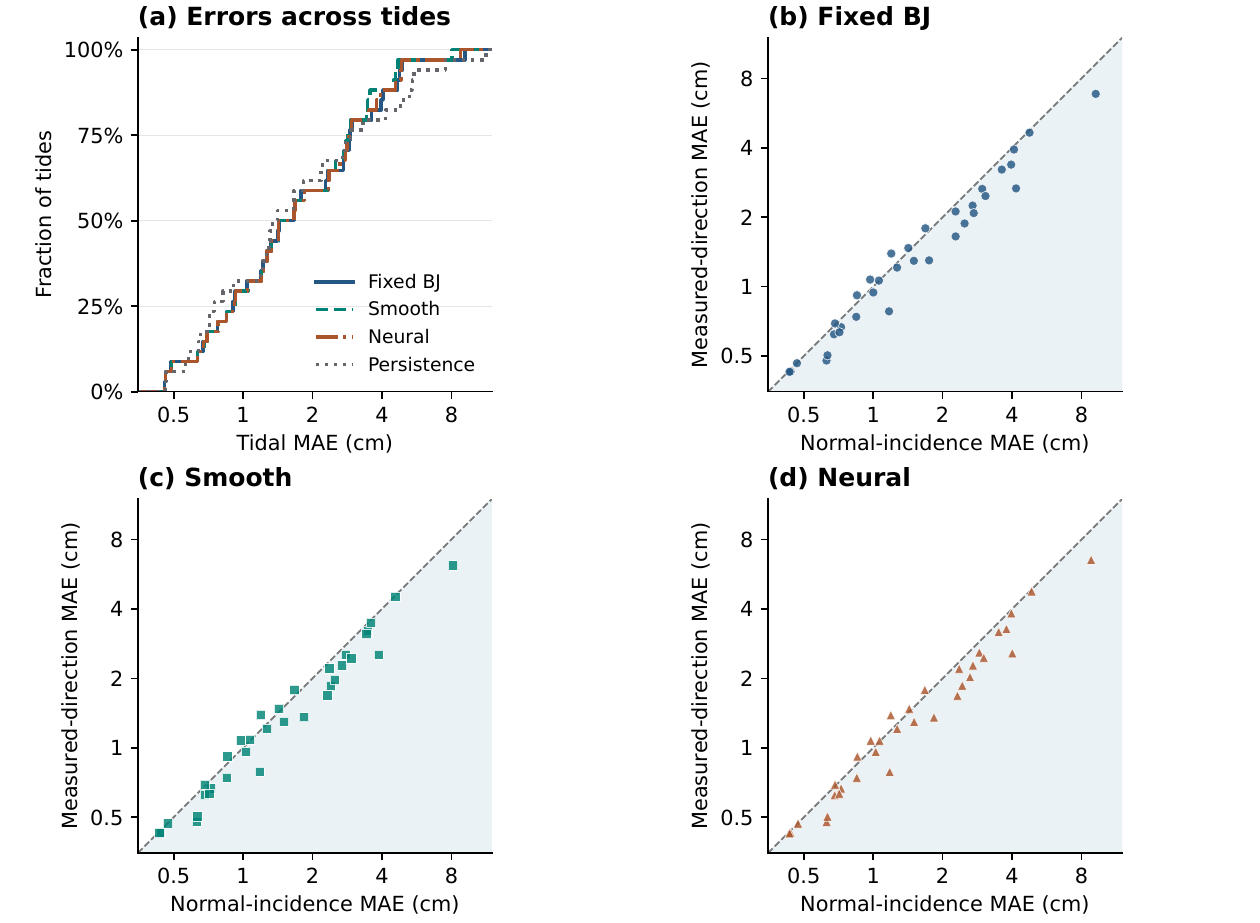}
\caption{Wave height prediction over 34 tidal cycles at Texel. (a) Cumulative distributions of the mean absolute error (MAE) across tides, using all 1,365 eligible wave records. (b--d) Paired tidal errors on the 1,200 records with an eligible direction. Each point represents one tide evaluated with the same records and targets under normal incidence and with refraction using the measured direction. For each model, 27 tides fall below the line of equal error. The constant outer height prediction has no directional dependence.}
\label{fig:texel-tests}
\end{figure}

An exploratory check used directions from a velocity instrument located about 0.32\,m from the outer pressure gauge. On the same 1,200 eligible records, we compared propagation normal to shore with propagation allowing for Snell refraction and the component of energy flux normal to shore. The latter calculation retained the same dissipation law and bathymetry. For fixed BJ the MAE fell from 2.01 to 1.73\,cm. The neural model's MAE fell from 1.99 to 1.72\,cm and the smooth model's from 1.92 to 1.68\,cm. The persistence control, which carries the boundary height to each station, has no directional dependence. For these records, the directional input changed the prediction more than the choice of a smooth or neural closure (Fig.~\ref{fig:texel-tests}). Currents and directional spreading remain outside the model.

\subsection{Breaking probability at beaches withheld from training}

Stringari and Power~\cite{mStringari2019} tracked broken waves on video and aligned them with pressure records for individual waves. We used the archived training labels, which were visually checked, and kept the much larger series labelled by the classifier out of this analysis. The release contains 13,252 labelled waves in 406 station records of five minutes each at seven Australian beaches. We calculated the fraction among the labelled waves in each record. All 36 records with zero labelled breakers came from three combinations of beach and instrument, each contributing 12. The remaining 370 fractions all exceeded 0.5. The investigators selected short intervals and the pressure processing imposed a detection threshold. This sample gives little information about the transition from occasional to frequent breaking and does not estimate the prevalence of breaking at those beaches over longer periods.

At the measured \(H_{\rm rms}\) and depth, all three propagation closures have exactly the same \(Q_b\). Their multiplier acts downstream of this calculation. When each beach received equal weight, this BJ estimate gave an MAE of 0.499 against the optical labels. Its mean signed error was \(-0.492\). We trained separate predictors of the labelled fraction on six beaches and evaluated them on the seventh, cycling through all locations. The inputs were \(\log(H_{\rm rms}/h)\) and \(kh\), using the local mean spectral period. Within each fold we standardised on its training locations, weighted beaches equally and assigned equal weight to records within a beach. We used the same squared probability loss and fixed regularisation convention for logistic and neural regressions. No learning step received labels from the test beach.

\begin{figure}[pos=htbp]
\centering
\includegraphics[width=\linewidth]{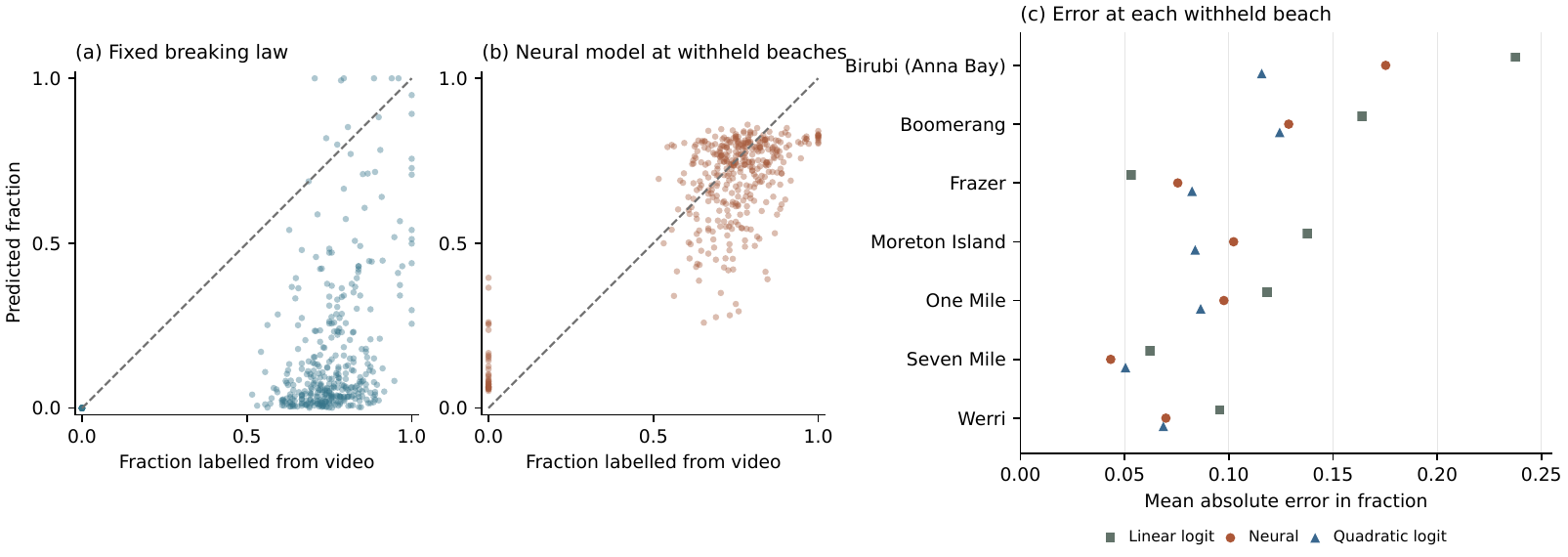}
\caption{The fraction among waves labelled from video at the Australian sites. Panels (a) and (b) show the common fixed breaking law and the directly supervised neural fraction model at measured local states. Each point is a station record. Panel (c) shows errors at individual beaches withheld from training. The quadratic logit was added after inspecting the prespecified controls.}
\label{fig:breaker-tests}
\end{figure}

With equal weight for each beach, predicting the mean of the training sites gave an MAE of 0.172. The calibrated BJ index gave 0.205, the linear logit with two inputs gave 0.124, and the supervised network with three hidden units gave 0.099. The last model improved on the linear logit at six beaches (Fig.~\ref{fig:breaker-tests}). We examined two simpler nonlinear controls after seeing these results. A quadratic logit with six parameters gave 0.087. A tree allowed one split on either input, with both leaf means and the split fitted on the six training beaches. Every fold chose the ratio of wave height to depth. The tree gave 0.077 and improved on the network at six beaches. Both comparisons are exploratory. The two groups occupied disjoint ranges of the ratio of wave height to depth. The largest ratio among records with no labelled breakers was 0.249 and the smallest among positive records was 0.276. That gap lets a threshold score well without showing how probability changes through the onset of breaking.

A historical field record probes the gap in the training labels. At Soldiers Beach, California, Thornton and Guza~\cite{cThornton1983} documented four successive measurements lasting 35 minutes each with observed fractions of about 0.63, 0.39, 0.20 and 0.05. Their Fig.~11 provides the ratio of height to depth as a predictor but lacks a matched local period at each record. We transferred the logistic model with one input trained on all seven Australian sites. It overpredicted all four fractions and gave an MAE of 0.229. Fixed BJ underpredicted them and gave 0.292. The exploratory tree with a single split trained on all seven Australian beaches used a threshold of 0.263 in the ratio of wave height to depth. On the four Californian records its error rose to 0.284, exceeding that of the logit with one input. The errors of the model with one input at the two intermediate fractions were about 0.28 and 0.40. The missing periods preclude an equivalent test of the full network with two inputs. Four sequential measurements on one beach cannot resolve its geographical performance.

\subsection{Paired observations of wave height and breaking in the Delft flume}

Boers~\cite{cBoers1996} imposed three irregular wave conditions on the same barred bed. Daly et al.~\cite{cDaly2012} showed the observed fraction in their Fig.~12 alongside two model estimates. We used the observed red symbols on a fixed grid with points at whole metres, giving 82 optical readings across the three conditions. One pixel spans approximately 0.006--0.007 in fraction. The \href{https://svn.oss.deltares.nl/repos/xbeach/skillbed/data/Boers/}{Deltares archive} supplies significant heights in the higher frequency band. Each condition has a measured seaward boundary and 73 interior height locations. We prescribed the experiment's nominal peak periods of 2.1, 2.1 and 3.4\,s and the archived geometry of the fixed bed. Each frozen closure propagated its own height to the optical locations before its implied fraction was scored.

On average across the three runs, the fixed law gave the smallest height error, while the smooth and neural corrections gave smaller errors for the breaking fraction (Table~\ref{tab:propagation}). A deliberately crude control exposes the compensation. If the offshore height is carried unchanged along the flume and combined with the varying local depth in the fraction formula, the fraction MAE falls to 0.106. Its height MAE rises to 4.98\,cm, the largest in the comparison. Inserting the measured local height into the same fraction formula gives a fraction MAE of 0.210. The better fraction score of the model that holds height constant is therefore compatible with a less accurate wave field. Halving the integration step or including measured setup does not resolve this discrepancy. Imaging constrains the occurrence of a broken wave. Estimating the energy lost during that event requires an additional observation or a model of how long the breaking wave persists.

\subsection{Loss of wave energy across two sandbars at Sylt}

Stre{\ss}er et al.~\cite{cStresser2022} estimated the loss of organised wave energy across two sandbars from Doppler radar on shore. For shoreward coordinate \(x\), their roller balance gives \(D_w=D_r+\partial F_r/\partial x\), where \(D_r\) is roller dissipation and \(F_r\) the roller energy flux. Applying the source's spatial difference and setting negative estimates to zero reproduces the observations in all 11,440 combinations of grid cell and hour used in our check. The truncation affects 379 of them. We integrated \(D_w\) from the Sylt archive~\cite{cSyltData} over two fixed reaches, from 1,100 to 330\,m and from 330 to 127.5\,m in offshore range. For each hour the offshore Waverider supplied significant height and peak period. The archived survey and tide supplied the depth profile. With no local refitting, each closure predicted the flux drop over each reach under normal incidence.

Eighty hourly records had complete radar coverage on both bars. The neural model gave the lowest error on the inner bar and the largest on the outer bar (Table~\ref{tab:sylt}). Its average with equal weight for each reach was within 0.005\,kW/m of the smooth correction. Both errors integrate over the entire length of each reach, so the values depend on where the reach ends. At the two pressure gauges, 52.5\,m apart, we also calculated the flux drop from the measured heights, local group velocities and common offshore period. An exploratory comparison restricted both instruments to exactly this reach and the same 51 hours. Fixed BJ had the lowest MAE against both estimates. The radar and pressure estimates themselves differed by 0.974\,kW/m in mean absolute terms. The source study also used these gauges to assess the radar scaling. The instruments thus supply complementary estimates from one storm, each with its own assumptions about wave direction and the energy balance. Neither measurement resolves turbulent dissipation directly.

\begin{table}[pos=htbp]
\centering
\caption{Mean absolute error of the three original models in integrated loss of wave energy at Sylt, in kW per metre of crest. The first three rows use the same 80 hours, with equal weight for the two reaches in the third row. The last two rows use matched hours and endpoints.}
\label{tab:sylt}
\begin{tabular}{@{}lrrrr@{}}
\toprule
Reach and observation & Hours & Fixed BJ & Smooth & Neural\\
\midrule
Outer bar, radar & 80 & 1.726 & 1.790 & 1.910\\
Inner bar, radar & 80 & 2.118 & 1.346 & 1.216\\
Mean of both reaches, radar & 80 & 1.922 & 1.568 & 1.563\\
52.5\,m, radar & 51 & 0.741 & 0.826 & 0.796\\
52.5\,m, pressure & 51 & 0.571 & 0.817 & 0.806\\
\bottomrule
\end{tabular}
\end{table}

\subsection{Predicting energy loss in two storms at Duck}
\label{sec:duck-storms}

The DUNEX radar at Duck, North Carolina, observed two storms separated by several calmer days \cite{cGrossmann2026,cDuckRadar2025}. We selected 27--29 October and 5--10 November 2021 before scoring the three frozen closures. At Duck one migrating sandbar crossed the survey line. We divided the measured footprint into two fixed reaches, with bounds at 121.8, 232.5 and 350.2\,m offshore in local coordinates. An independent acoustic wave gauge in 4.5\,m of water supplied significant wave height and peak period. Its location was about 340\,m alongshore of the radar transect. The \href{https://chldata.erdc.dren.mil/thredds/catalog/frf/catalog.html}{24 October survey} and \href{https://tidesandcurrents.noaa.gov/stationhome.html?id=8651370}{observed tide} set the depths for both events. Of 72 and 144 hourly radar snapshots, respectively, 69 and 91 had an incident record that passed quality control and water deeper than 0.10\,m along the entire model path. In November, 40 hours failed the depth criterion and 13 lacked a usable incident wave record.

Both sites used the same family of Doppler radar retrievals. To put the archived roller fields on a common basis, we integrated the signed balance from the landward endpoint \(x_l\) to the seaward endpoint \(x_s\), with the coordinate increasing offshore and \(F_r\) positive shoreward,
\begin{equation}
 \mathcal L_{l,s}=\int_{x_l}^{x_s}D_r(x)\,\mathrm{d}x+F_r(x_l)-F_r(x_s).
 \label{eq:reachloss}
\end{equation}
The result is estimated power transferred out of organised waves per metre of wave crest. Recomputing Sylt this way, with negative contributions retained, changed the errors in Table~\ref{tab:sylt} slightly and preserved the best model on each bar.

\begin{table}[pos=htbp]
\centering
\caption{Mean absolute error in the loss of wave energy inferred from radar (kW/m). Within each reach the three models use the same hours, measured peak period and signed energy budget from Eq.~\eqref{eq:reachloss}. Bold marks the lowest MAE among the three original models. The smooth and neural corrections were fitted with training suite 17.}
\label{tab:stormtransfer}
\begin{tabular}{@{}llrrrr@{}}
\toprule
Storm & Reach & Hours & Fixed BJ & Smooth & Neural\\
\midrule
Sylt, 2016 & Outer bar & 80 & \textbf{1.69} & 1.80 & 1.92\\
 & Inner bar & 80 & 2.18 & 1.37 & \textbf{1.21}\\
\addlinespace
Duck, October 2021 & Seaward & 69 & \textbf{2.67} & 3.04 & 2.96\\
 & Landward & 69 & 2.44 & 2.04 & \textbf{1.92}\\
\addlinespace
Duck, November 2021 & Seaward & 91 & 2.84 & 2.25 & \textbf{2.18}\\
 & Landward & 91 & 3.94 & 3.31 & \textbf{3.18}\\
\bottomrule
\end{tabular}
\end{table}

In October the fixed law gave the smallest seaward error, 2.67\,kW/m against 2.96 for the network. Landward the network reduced the error from 2.44 to 1.92\,kW/m. In November the network gave the lowest error on both reaches, 2.18\,kW/m seaward and 3.18\,kW/m landward (Table~\ref{tab:stormtransfer}). The same models had the lowest MAE when we kept only the 11 hours in October and 48 hours in November that overlapped independently catalogued intervals of high waves \cite{cSciaudone2022}. During the October overlap the three seaward errors were within 0.033\,kW/m. A post hoc extension through the end of the catalogued storm added two usable hours on 30 October. Fixed BJ still gave the smallest seaward error (1.74\,kW/m, compared with 1.90 for each correction). The hours within each event share a storm and provide little basis for estimating uncertainty across storms.

The distinction between a correction to the fixed law and an advantage specific to the network was clearest on the landward reaches. With training suite 17, the network reduced the radar MAE relative to the additive polynomial by 0.023\,kW/m at Sylt, 0.055 at Duck in October and 0.032 at Duck in November (Table~\ref{tab:radarcontrols}). The additive polynomial gave the lower error in all three storms with suite 37 and in both Duck storms with suite 73. Both models improved on the fixed law in all nine comparisons. In the expanded comparison, the prescribed varying index gave the lowest landward radar MAE in both Duck storms (1.02\,kW/m in October and 2.05\,kW/m in November). At Sylt its MAE was 2.33\,kW/m, compared with 1.21 for the original network. The November Duck network still overestimated radar loss by 3.13\,kW/m on average. The same storms recur across suites.

We resampled paired hourly error differences in 12\,h UTC blocks within each storm. With suite 17 the percentile intervals for network minus additive polynomial error spanned zero at Sylt and in November at Duck. At Duck in October the interval was $[-0.106,-0.003]$\,kW/m with six blocks of 12\,h and $[-0.141,0.010]$\,kW/m with three daily blocks. The intervals describe sampling variation within each recorded storm, conditional on the measurements and fitted models.

The additive polynomial omits interactions in the argument of the bounded multiplier. We fitted a second polynomial with four cross terms between the same two inputs, retaining 13 coefficients and the same synthetic tuning procedure. With suite 17 the network's advantage over this polynomial was 0.00165\,kW/m at Sylt, 0.00021 in October at Duck and 0.01112 in November at Duck. All three 95\% percentile intervals from 12\,h blocks included zero. Across the nine storm and suite combinations, the polynomial with interactions gave the smaller error in three (Table~\ref{tab:radarcontrols}). For suite 17 at Duck in October, dropping 27 October left 46 hours and changed the sign of the difference: the polynomial then had the lower MAE by 0.00143\,kW/m. Dropping either of the other two days retained the original order. The intervals spanning zero do not establish equivalence, and three storms at two sites give little information about the expected margin at a new coast.

Among the three original models, the period and the survey altered the ordering. On the same 69 October hours, substituting mean period for peak period gave seaward errors of 2.49, 2.32 and 2.25\,kW/m for fixed, smooth and neural closures. Substituting the 12 November survey for the bed surveyed before the storm gave the fixed law the smallest October error averaged over the two reaches. This retrospective calculation measures sensitivity to the evolving bed. With the later survey and the same radar target, fixed BJ gave the lowest landward MAE in October and the smooth correction gave the lowest in November (Table~\ref{tab:surveys}). Direction was usable for 56 of the November hours. On that subset fixed BJ had the smallest seaward error under normal incidence. With refraction, the network gave the lowest seaward MAE, 0.012\,kW/m below fixed BJ.

Two pressure gauges on the northern instrument line provide a separate estimate over 46.6\,m. We computed the signed flux drop from their measured heights and the local group velocities at the common peak period. With the bed surveyed before the storm, fixed BJ had the smallest error against the pressure estimate in October and November (2.58 and 2.28\,kW/m, across 60 and 67 hours). Fixed BJ also gave the smallest flux-drop error in both storms when we integrated the individual pressure spectra. Between the same positions along the transects and over the same hours, the network gave the smallest error against the radar estimate on a transect about 360\,m farther south in both storms. The footprints, sampling durations and retrievals differ, so this comparison cannot isolate an instrument effect. At the landward pressure gauge the depth calculated from survey elevation and tide exceeded the archived depth estimated from pressure by a median of about 1.4\,m in October and 1.5\,m in November. With the bed surveyed after the storm, the network gave the lowest November pressure-based flux-drop error. On the 67 paired November hours, fixed BJ gave the smallest error when only the forecast bed or only the bed used to calculate the pressure target was changed. The network gave the smallest error only when both calculations used the later survey (Table~\ref{tab:surveys}).

\subsection{Landward and seaward loss of wave energy flux at Torrey Pines}
\label{sec:torrey}

At Torrey Pines State Beach, California, Fiedler et al.\ \cite{cFiedler2021,cScarp2021} measured the water surface with a laser on a truck, a laser on a hovering drone and buried pressure sensors along one transect normal to shore. The laser lines have slightly different alongshore footprints. The instruments sampled an energetic sea on 14 December 2019 and a narrower surf zone on 24 February 2020. We used the December D3 hover for the comparison across three instruments. The published series covers P5, P4 and P3, at $-76.8$, $-37.2$ and $-16.3$\,m, with $x$ increasing toward land. Even the outer reach lies inside the December surf zone. The offshore station at Torrey Pines Outer, approximately 12\,km away, supplied an independently measured frequency spectrum. Bathymetric surveys bracketed each visit by three to four days. We placed the model boundary at $x=-95$\,m using the median significant height measured by the truck in the wind sea and swell band over a 4\,m interval (1.011\,m), seaward of both reaches.

\begin{figure}[pos=htbp]
\centering
\includegraphics[width=.93\linewidth]{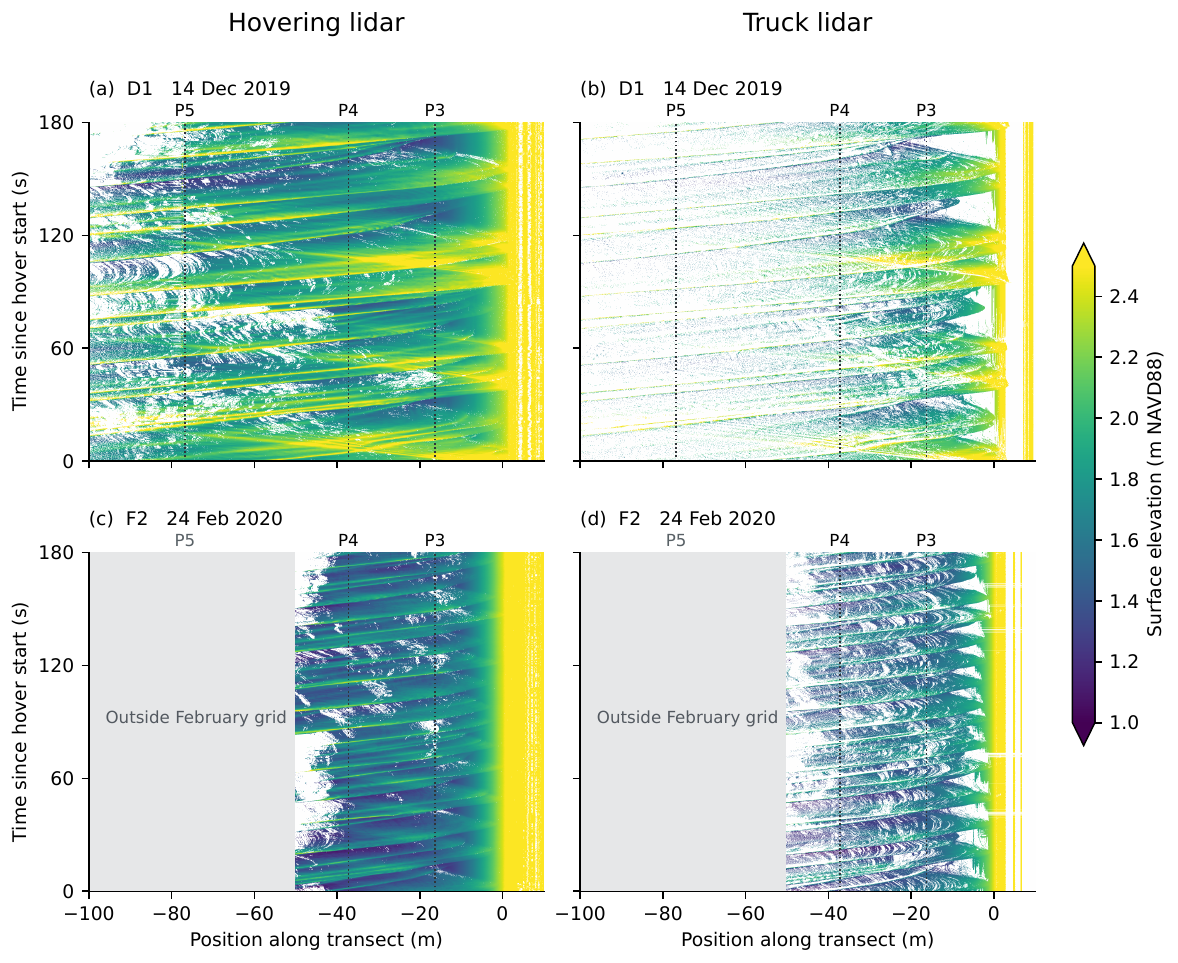}
\caption{Surface elevation along the Torrey Pines transect during the first 180\,s of D1 (14 December 2019, top) and F2 (24 February 2020, bottom). The hovering lidar (left) and truck lidar (right) share one elevation scale relative to NAVD88. White cells mark missing returns on the archived grid. Grey marks positions outside the February grid. Vertical guides mark the pressure stations within each grid. The records are displayed at 10\,Hz and 0.1\,m spacing with no gap filling. Data from Fiedler et al.\ \cite{cScarp2021,cFiedler2021}.}
\label{fig:torrey-lidar}
\end{figure}

Fig.~\ref{fig:torrey-lidar} shows the first three minutes of one hover on each date. During F2 the pressure gauge P5 lay seaward of the optical grid. On D1, 80.8\% of the cells on the grid had a return from the hovering lidar and 27.6\% had a return from the truck. These percentages count all positions and sampling times in the displayed interval. Gaps in the truck returns interrupt individual wave crests. Both features matter when requiring two instruments to observe the same reach at the same time.

\begin{figure}[pos=htbp]
\centering
\includegraphics[width=0.98\linewidth]{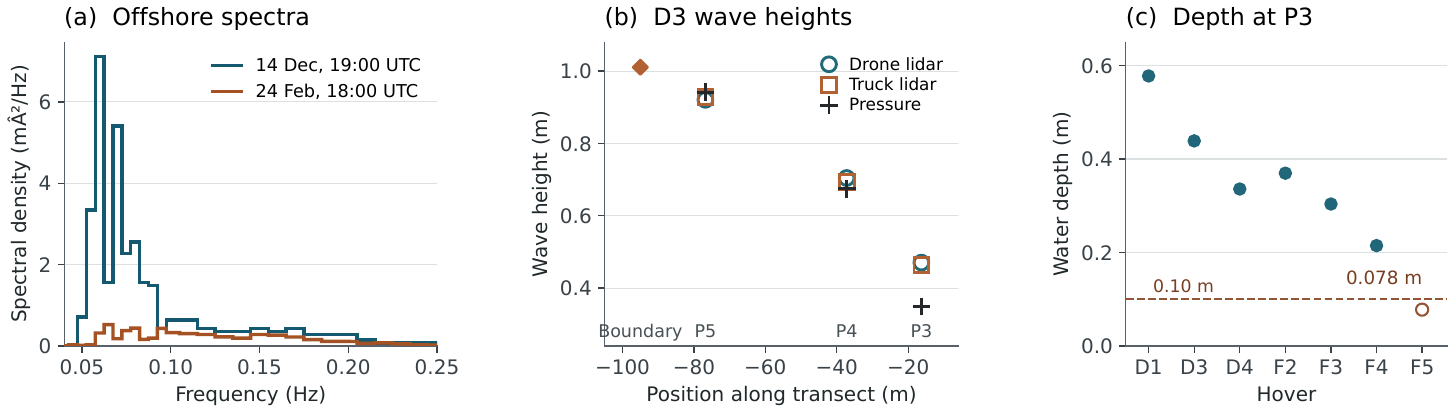}
\caption{Measured inputs and comparison sites at Torrey Pines. (a) Two offshore spectra from \href{https://www.ndbc.noaa.gov/station_page.php?station=46225}{buoy 46225}, shown at their archived UTC hour labels. The December spectrum peaks at a lower frequency and has a higher peak density. (b) Significant heights in the wind sea and swell band during the 17 minutes of hover D3 in December. The diamond marks the truck height used at the independent boundary. The three observations at P3 separate near the swash edge. Station coordinates and D3 heights were recovered from Figs.~1 and~4 of Fiedler et al.\ \cite{cFiedler2021}. (c) Depth at P3 for each hover, calculated from the tide at the hover midpoint and the surveyed bed. The open symbol marks F5, where 0.078\,m falls below the 0.10\,m threshold for the landward reach. Fig.~\ref{fig:profiles} shows both survey profiles.}
\label{fig:torrey}
\end{figure}

Fig.~\ref{fig:torrey} relates the offshore forcing to the station heights and the water depth used at P3. For each instrument we estimated the shoreward wave power at a station as $F_{\rm ss}=\rho g\int_{0.04}^{0.25} S_\eta(f)C_g(f,h)\,\mathrm df$, using the measured tide and surveyed bed to obtain $h$. The calculation treats all measured variance as normally incident and neglects currents. The difference between endpoints can therefore reflect wave direction, reflection and transfers across the frequency band as well as breaking. For the D3 reconstruction, the heights published for the entire hover set the variance at each endpoint, $H_{\rm ss}^2/16$. A common excerpt lasting four minutes supplies the local spectral shape, estimated in overlapping 120\,s Hann windows separately for each instrument. This reconstructs flux over the full hover from measurements on two timescales. The target stayed fixed when the model period changed. The buoy spectrum with sampling midpoint nearest the excerpt supplied $T_p=16.67$\,s and $T_{m01}=m_0/m_1=11.11$\,s. The adjacent earlier spectrum gave periods of 15.38 and 11.37\,s, with the same model giving the smallest error in each comparison.

\begin{table}[pos=htbp]
\centering
\caption{Torrey Pines D3. Mean absolute error in the flux drop reconstructed over 17 minutes (kW/m) across the two lidars and pressure. Each row compares three frozen models on the same observation and boundary. The final column gives the span of the three instruments' estimated losses in kW/m. The three readings describe one hover.}
\label{tab:torrey}
\begin{tabular}{@{}llrrrr@{}}
\toprule
Reach & Forcing & Fixed BJ & Smooth & Neural & Observed drop \\
\midrule
Seaward, P5--P4 & $T_p$    & \textbf{0.558} & 0.889 & 0.844 & 1.165--1.336 \\
                & $T_{m01}$ & \textbf{0.393} & 0.713 & 0.700 & 1.165--1.336 \\
Landward, P4--P3 & $T_p$    & \textbf{0.196} & 0.310 & 0.309 & 0.730--0.798 \\
                 & $T_{m01}$ & 0.357 & \textbf{0.125} & 0.136 & 0.730--0.798 \\
\bottomrule
\end{tabular}
\end{table}

Fixed BJ gave the smallest seaward flux-drop error against all three instruments at both periods (Table~\ref{tab:torrey}). A separate bound checks how much this result depends on the spectral shape estimated over four minutes. With the height measured over 17 minutes held fixed, the endpoint flux lies between $\rho g(H_{\rm ss}^2/16)$ times the smallest and largest group speed in the observed band. Fixed BJ gave the smallest error for each instrument and period over the full range of these seaward flux drops. The corresponding landward bounds admit either fixed BJ or the network at the peak period. With the measured spectral shapes, the fixed law had the smallest landward error at the peak period and the smooth correction at the mean period. Reducing the model water depth by 0.10\,m gave the network the smallest landward error at the mean period.

Using spectra from those four minutes directly while retaining the same offshore boundary height changed the landward errors under peak period forcing to 0.483, 0.0283 and 0.0282\,kW/m for fixed, smooth and neural closures. The two learned predictions are effectively tied at this scale. Starting the model at P5 with contemporaneous pressure instead gave 0.350, 0.0930 and 0.0931\,kW/m for targets from the same four minutes. At P3 the wave height estimated from pressure over the full hover was 0.349\,m against 0.464 and 0.470\,m from the lasers (Fig.~\ref{fig:torrey}). These differences in time support and measurements near the edge of the swash zone limit the evidence for a landward ordering. Fixed BJ gave the smallest seaward flux-drop error under all four combinations of boundary and observation window.

\paragraph{Seven hovers with native pressure and laser records.}
The revised SCaRP release contains three usable hovers on 14 December (D1, D3 and D4) and four on 24 February (F2--F5). Fiedler et al.\ excluded D2 and F1 for positioning errors \cite{cFiedler2021,cScarp2021}. For each retained flight we matched the native UTC midpoint to the nearest verified tide and offshore spectral acquisition midpoint. We used the revised surface elevations reconstructed from pressure with a nonlinear correction at 2\,Hz and the original laser elevations at 10\,Hz. At each station we took the median laser elevation within 0.5\,m from cells present in both gridded products for that laser. We used 120\,s Hann windows starting 60\,s apart. Each required trace had to cover both edges of the window, with at most 5\% missing samples. We interpolated bounded internal gaps of at most 1\,s. The accepted windows supplied both the endpoint flux spectra and the forcing height. Changing the representative model period left the observed flux drop fixed.

\begin{figure}[pos=htbp]
\centering
\includegraphics[width=\linewidth]{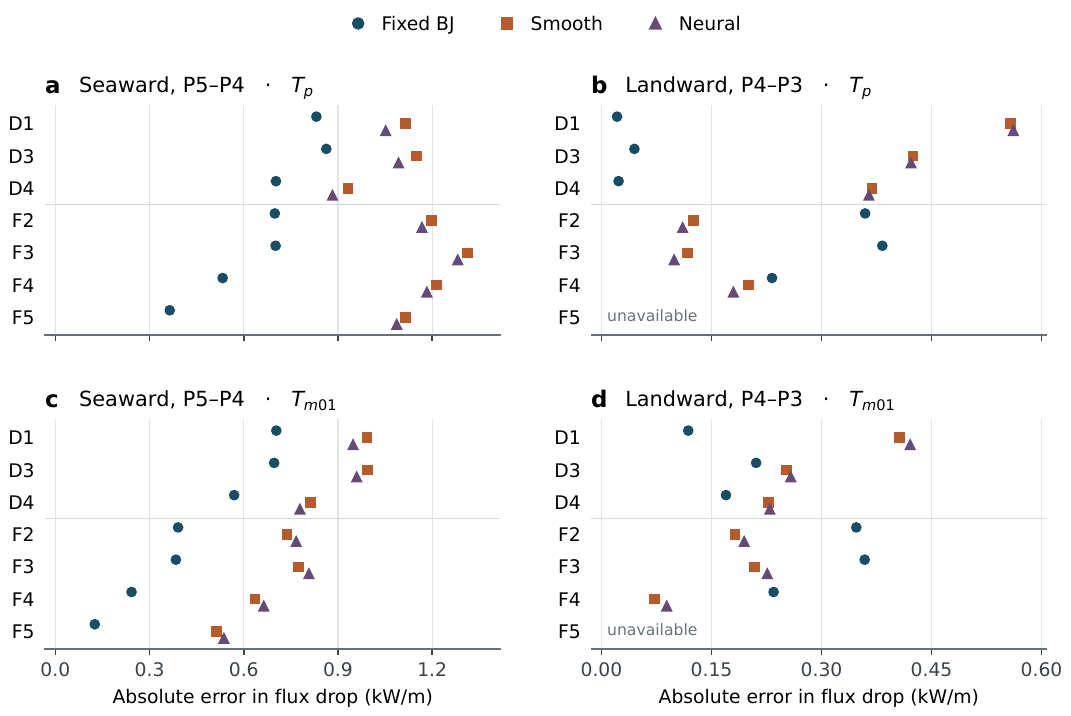}
\caption{Errors in the flux drop from the original Torrey Pines pressure observations. The measured P5 spectral height drives all three models in every panel. Each point gives the absolute error for one flight on its common accepted windows. Columns separate the reaches. The two rows use the peak and mean periods of the same measured buoy spectrum. The survey and tide gave 0.078\,m of water at P3 on F5, below the 0.10\,m analysis threshold.}
\label{fig:torrey-flights}
\end{figure}

Using the P5 pressure height to force the model gave a common design across all seven hovers (Fig.~\ref{fig:torrey-flights}). P5 is the observed outer endpoint of the seaward reach and lies about 40\,m seaward of the landward reach. Of the three models tested on the seaward reach P5--P4, fixed BJ had the smallest absolute error over the full record in every flight at both periods. Its closest margin over either correction was 0.180\,kW/m. Fixed BJ also gave the smallest flux-drop error at both periods in all 36 aligned pressure blocks lasting four or eight minutes when each block supplied its own height. Using one height from all the blocks lasting four minutes changed two results under the mean period on F4. The network gave the smallest error for the block starting at minute 0, and the smooth correction for the block starting at minute 12. Against the December drone observations, fixed BJ gave the smallest seaward flux-drop error at both periods with the boundary at $-95$\,m. This spatially separate boundary yielded six common windows on D1 and just one each on D3 and D4. The February drone grid began at $-50$\,m, so pressure supplied the February seaward comparisons.

Among the three original models, fixed BJ gave the smallest landward flux-drop errors on D1, D3 and D4 with P5 pressure forcing. On the February hovers F2, F3 and F4, the network gave the smallest errors at $T_p$ and the smooth correction at $T_{m01}$. The network's errors under peak period forcing were 0.111, 0.099 and 0.180\,kW/m, respectively. Its advantage over the smooth model was 0.014--0.020\,kW/m. Replacing P5 forcing with the measured P4 height reversed this result on exactly the same February pressure windows. Fixed BJ now had the smallest error at both periods on all six eligible flights. Fixed BJ also gave the smallest landward flux-drop error at both periods on all six flights when the drone supplied both the flux-drop estimate and the P4 boundary height. The F5 pressure instrument recorded waves at P3, but the depth calculated from the surveyed bed and tide fell below the propagation threshold (Fig.~\ref{fig:torrey}c).

We first compared fixed BJ, the smooth and neural corrections, and the additive polynomial on the same February pressure windows. For suite 17 with P5 forcing at \(T_p\), the additive polynomial gave flux-drop errors of 0.094, 0.085 and 0.171\,kW/m on F2, F3 and F4, below the network on all three hovers. For suite 37 the network gave the smallest errors on all three. For suite 73 the network gave the smallest error on F2 and the additive polynomial gave the smallest errors on F3 and F4. With P4 forcing, fixed BJ gave smaller flux-drop errors than the smooth, neural and additive polynomial corrections in every comparison. When we also included the scalar multiplier and the prescribed varying index, the varying index gave the smallest errors on F2 and F3 and the scalar multiplier gave the smallest error on F4 with P5 forcing, suite 17 and \(T_p\). With P4 forcing, the varying index gave the smallest flux-drop error at both periods for all six eligible hovers under every training suite (Table~\ref{tab:pressurecontrols}). At P4 the same pressure record contributes to the prescribed incident height and the observed flux drop. The error in the predicted flux drop equals the P4 flux residual minus the P3 residual. On F2 at \(T_p\), the original network overestimated both endpoint fluxes by 1.391 and 1.502\,kW/m with P5 forcing. The small difference concealed a substantial bias at both stations. With P4 forcing, the residuals were 0.017 and 0.391\,kW/m. With P4 forcing, the varying index gave the smallest flux-drop error throughout the gain test, which varied the P4 elevation amplitude by up to 5\% in both the pressure target and the boundary height. These amplitudes are sensitivity scenarios. We have no independent estimate of the common calibration error. In a separate check we scored only the absolute flux error at P3, which did not supply the boundary height. At nominal gain the varying index had the smallest P3 error for every eligible hover and both periods under all three training suites. Its margin over the next lowest error ranged from 0.034 to 0.194\,kW/m. It also retained the lowest P3 error at each of the four perturbed P4 gains. This comparison uses the same hovers and the same pressure reconstruction as the flux drop comparison.

For the three original models, a joint pressure, truck and drone comparison passed the native window criteria only on the F4 landward reach. The two accepted windows started seven and ten minutes into the flight. At P4 both lasers and the pressure sensor resolve the same sequence of crests in the first window, with differences near the peaks and troughs (Fig.~\ref{fig:f4}). With P5 pressure forcing, the network had the smallest absolute error averaged across the three instruments at $T_p$ (0.205\,kW/m versus 0.210 for fixed BJ and 0.226 for smooth). Fixed BJ gave the smallest flux-drop error against the truck observations alone. At $T_{m01}$ the smooth correction gave the smallest error averaged across the three instruments (0.054\,kW/m). When the truck measurement at $-95$\,m supplied the boundary, no hover had a window that met the criteria for all three instruments. This distinction matters when comparing the native results with the D3 reconstruction from the published figures in Table~\ref{tab:torrey}.

After we included the polynomial with interactions, the prescribed varying index still gave the smallest flux-drop error in all 36 nominal-gain comparisons with P4 forcing. Under this boundary condition, it also gave the smallest error for P3 flux alone at each of the five gains. With P5 forcing at nominal gain, the interaction polynomial gave the smallest flux-drop error on F4 at the mean period in suite 73, the only case in which adding it changed the model with the smallest error.

\begin{figure}[pos=htbp]
\centering
\includegraphics[width=\linewidth]{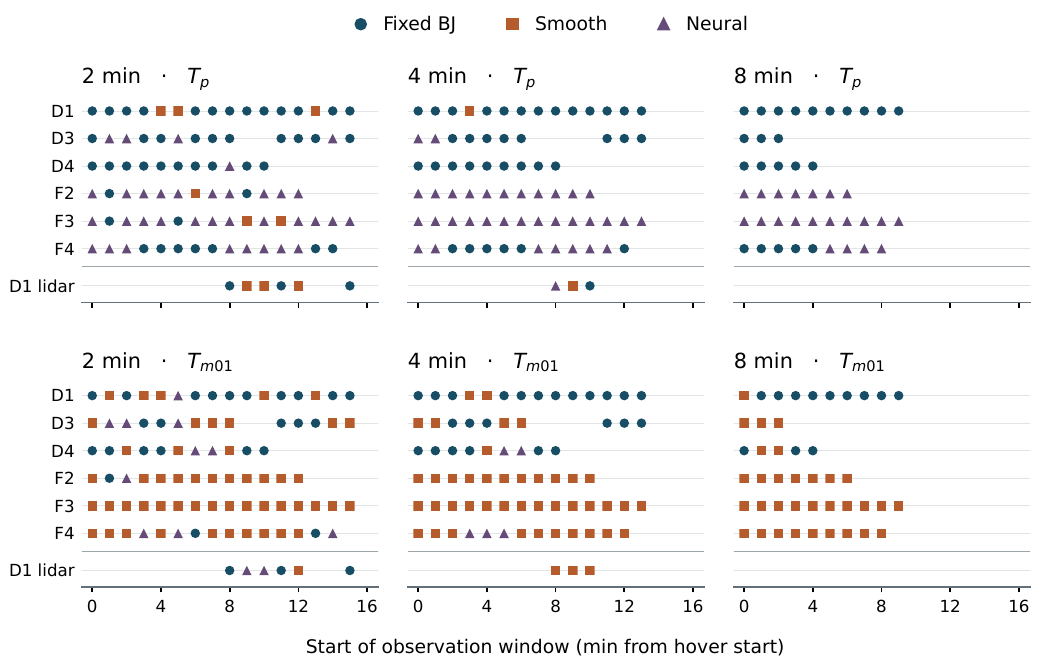}
\caption{Each symbol identifies the model with the smallest absolute error in the landward P4--P3 flux drop among the three original models for a span starting at the indicated minute. The first six rows in each panel use pressure with the boundary at P5. The separate D1 lidar row uses the drone at $-95$\,m. Every span supplies its own boundary height. Four minutes requires three consecutive 120\,s windows. Eight minutes requires seven. Gaps mark unavailable starts.}
\label{fig:torrey-windows}
\end{figure}

\paragraph{Observation duration and the landward ranking.}
We compared the three original models over all complete spans of two, four and eight minutes, shifting the start by one minute each time (Fig.~\ref{fig:torrey-windows}). This pressure sensitivity analysis followed the comparison using each full hover. With P5 forcing on F2 and F3, the network gave the smallest flux-drop error at $T_p$ and the smooth correction at $T_{m01}$ for every span of four or eight minutes, using either a height from each span or one estimated over all eligible windows. At $T_p$ on F4, fixed BJ gave the smallest error in the first five eight-minute spans and the network in the last four. The network still gave the smallest mean absolute error across the nine starts (0.190\,kW/m, against 0.213 for smooth and 0.224 for fixed BJ with heights estimated separately for each span). The smooth correction gave the smallest error at $T_{m01}$ for all nine starts. At the shared P4 boundary, fixed BJ gave the smallest flux-drop error in every February pressure span at both periods. Overlapping starts describe variation within a hover.

On D1 the $-95$\,m drone boundary and the two landward stations shared six windows covering eight minutes in two stretches. Over those windows, fixed BJ gave the smallest flux-drop error at $T_p$ and the smooth correction at $T_{m01}$. For spans of four minutes starting at minutes 8, 9 and 10, the model with the smallest error at peak period changed from neural to smooth to fixed BJ. At the first start the neural and smooth errors differed by 0.0041\,kW/m. Using the height estimated over all eligible windows gave the smooth correction the smallest error at the first two starts. At the mean period, the smooth correction gave the smallest error in all three spans when the height was estimated separately for each span. Using the P4 drone boundary gave fixed BJ the lowest error under both periods for every eligible span of eight minutes, with ten start times on D1 and seven on F3. F2 supported five starts for spans of four minutes and none for spans of eight minutes with this sensor and boundary.

In a final sensitivity test of these three models near the swash edge, we shifted the model water level by $\pm0.10$\,m, recomputing group speeds in the observed flux at each depth. The three models kept the same ordering by seaward pressure-based flux-drop error on all seven hovers at both periods under both shifts. The landward flux-drop error order stayed the same on F2 and F3 at both periods. With the lower water level on F4, fixed BJ gave the smallest landward error at $T_p$ and the network at $T_{m01}$. On F5, raising the level brought the nominal 0.078\,m depth at P3 to 0.178\,m and admitted 15 pressure windows. The archived P3 pressure burst also carries a depth field of 0.721\,m. Its equivalence to the tide minus the surveyed bed at the hover midpoint could not be established. We retained the original depth criterion. With the assumed rise in water level we could score the F5 landward reach. The network gave the smallest flux-drop error at $T_p$ and the smooth correction at $T_{m01}$.

\section{Experimental designs for testing closure transfer}
\label{sec:benchmark}

At Torrey Pines the network could match the flux drop even while overestimating the flux at both gauges. At Duck a change in the breaking index had a larger effect on landward radar error than changing the flexible correction. Each explanation suggests a different experiment. Table~\ref{tab:benchmark} lists the information that would resolve the ambiguity in the comparisons above.

\begin{table}[pos=htbp]
\centering
\caption{Proposed tests with independent outcomes. Every closure should receive the same forcing observations and the same opportunity for local adaptation.}
\label{tab:benchmark}
\begin{tabularx}{\linewidth}{@{}>{\raggedright\arraybackslash}p{0.22\linewidth}YY@{}}
\toprule
Physical target & Change in design & Outcome to withhold\\
\midrule
Recovery of a shared law under biased forcing & Introduce a bias shared by a deployment, with a second seaward sensor to estimate it independently. & Segment losses in an independent spectral simulation and heights at gauges unused for calibration.\\
\addlinespace
Transfer of the breaking probability at onset & Record video and pressure for individual waves across the range of breaking fractions at additional beaches. & A complete beach with local wave period, ratio of wave height to depth and occurrence labels.\\
\addlinespace
Location of energy loss from waves & Pair incident directional spectra with spatially resolved roller observations and simultaneous pressure records along the transect. & Change in energy flux over prespecified reaches with uncertainty in currents, reflection and the roller retrieval.\\
\bottomrule
\end{tabularx}
\end{table}

\subsection{Unknown forcing and a shared closure}
In the numerical test, a single outer gauge supplied a boundary update derived from approximate shoaling and instrument precision. A coherent bias in that gauge could be carried to every event. One can test this by adding a gain error shared by all events in a deployment and fitting the shared closure under three treatments of incident height. The first uses the gauge value directly. The second estimates an offset within the calibration uncertainty. The third integrates over offsets with a prior determined from an independent sensor. The loss law, observation budget and allowable forcing errors must be the same in each comparison. Hierarchical inference for shared neural terms and parameters specific to each system already provides a precedent \cite{mZhang2026}. Separate scores for segment loss and boundary bias would show whether both are recovered.

A simulation that resolves frequency and direction, shifts the breaking threshold and includes energy loss through bottom friction would give a more demanding test of Eq.~\eqref{eq:closure} than a refinement of the same numerical grid. A multiplier cannot introduce a missing physical mechanism where its baseline vanishes. Models that learn onset, rate after onset, or both could be compared under the same information budget. Targets should include the incident flux, loss from the band of short waves and the part of that loss attributed to breaking. Training the model until a held gauge is well predicted would constrain only a combination of these quantities.

\subsection{Sampling requirements at additional coasts}
The direction of the incident waves, local bathymetry and a common time window matter even for a network with only two features. On opposite sides of a bar, similar heights can coexist with different histories of breaking and roller transport. The Australian and Californian comparisons suggest a sampling requirement. Counts of individual breaking waves should cover the intermittent transition between rare and sustained breaking, with the number of eligible waves and the detection threshold retained. A model of persistence or advection of a broken crest could then be compared with a model that uses only the local wave state \cite{cDaly2012}. Pictures collected only in visibly intense white water leave little leverage on that comparison.

A geographic transfer study also needs to specify the observations available at a new coast. Predicting every interior height from a seaward measurement and a survey is one deployment. Assimilating an interior gauge before predicting the other stations is a second deployment. A fixed physical closure and a learned one should have equal access to that gauge. At Duck the choice of period changed which model gave the smallest seaward radar MAE on the same October records. Archiving the incident spectrum and the timing of each survey would let another group compare the closures under the same forcing and geometry. Withhold whole storms, campaigns or beaches according to the intended prediction, and preserve their grouping when estimating uncertainty. Historical Duck observations have already informed several published physical relations \cite{cRuessink2003,mSeyedalipour2026}. These contacts matter when interpreting a nominally independent benchmark.

\section{Conclusions}
A wave gauge landward of a sandbar records the energy that reaches it. To estimate how much energy was lost to breaking, the incident flux and competing transfers must also be constrained. In the numerical experiments, an additional boundary measurement reduced the error in predicted height more than replacing the smooth correction with the network. Across 34 tides at Texel the smooth model gave the smallest height error. In the flume, carrying the offshore height unchanged gave poor height predictions yet reproduced breaker counts comparatively well. Agreement with one observed quantity leaves other parts of the energy balance unresolved.

The most consistent evidence for a correction to the breaking rate came from the landward radar reaches. Under peak period forcing, the network and both polynomials reduced the error relative to fixed BJ in all three storms and all three training suites. A polynomial with the same number of coefficients and four interaction terms came within 0.012\,kW/m of the network in each storm for the initial suite and had lower error in three of the nine storm and suite comparisons. The prescribed varying index gave the lowest landward radar MAE in both Duck storms. At Sylt, its MAE exceeded that of fixed BJ. The three storms at two coasts share a family of radar retrievals. They establish the ranking on these records and leave the choice of architecture at another coast unresolved.

The pressure observations at Torrey Pines identify a separate source of variation. With P5 forcing, the model with the smallest February flux-drop error depended on the representative period and the nonlinear corrections included in the comparison. When the pressure at P4 set the incident height, fixed BJ had lower error than the scalar, smooth, neural and both polynomial corrections in all 36 nominal comparisons. The prescribed varying index gave the smallest flux-drop error on all six eligible flights from the two survey days at both periods. It also gave the smallest error for P3 flux alone. At F2 a small error in the predicted drop concealed large errors of the same sign at both endpoints. For prediction at a new coast, the most informative test would measure the incident directional spectrum independently and observe the same reach with pressure and radar during additional storms. Such a design would separate an improvement in propagated wave energy from an improvement specific to one way of measuring loss.

\section*{Research ethics}
Not applicable. This study used numerical simulations and publicly available coastal observations.

\section*{Informed consent}
Not applicable.

\section*{Author contributions}
All authors have accepted responsibility for the entire content of this manuscript and approved its submission. Mingjin Lou conceived the study, formulated the research questions, defined the scope of the numerical and field comparisons, and wrote the original draft. Ze Dong reviewed the manuscript.

\section*{Conflict of interest}
The authors state no conflict of interest.

\section*{Research funding}
No funding.

\section*{Data availability}
Processed data, model parameters and analysis code are available upon reasonable request.

\appendix
\section{Additional observations and model comparisons}
\label{app:validation}
\setcounter{figure}{0}
\setcounter{table}{0}
\renewcommand{\thefigure}{\thesection.\arabic{figure}}
\renewcommand{\thetable}{\thesection.\arabic{table}}
\renewcommand{\theHfigure}{appendix.\thesection.\arabic{figure}}
\renewcommand{\theHtable}{appendix.\thesection.\arabic{table}}

\subsection{Torrey Pines observations}
\begin{figure}[pos=htbp]
\centering
\includegraphics[width=.90\linewidth]{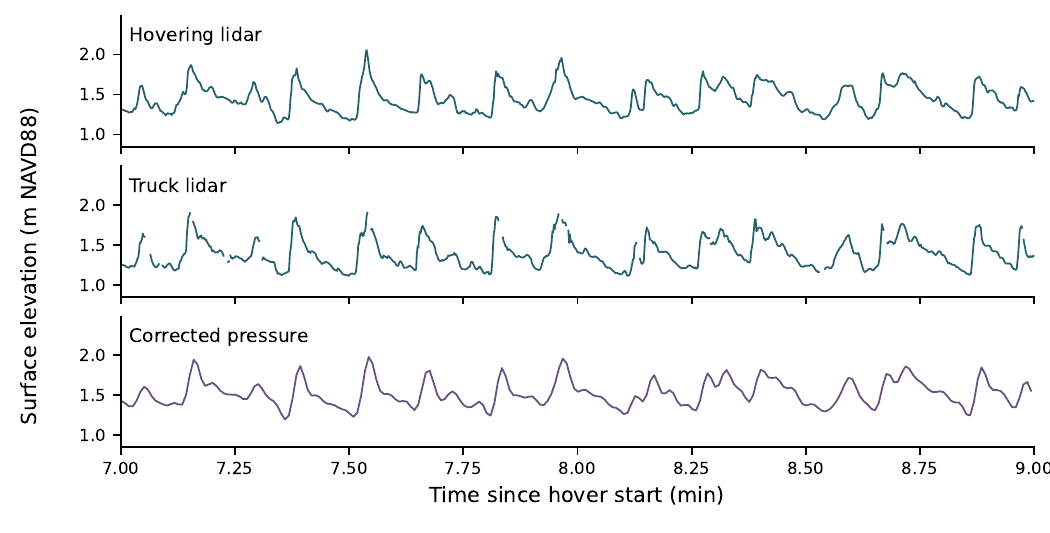}
\caption{Water surface elevation at P4 during hover F4 on 24 February 2020. The first window accepted for all three instruments on the landward reach runs from minute 7 to minute 9. The two lidars sampled at 10\,Hz and the pressure reconstruction at 2\,Hz. All panels share the same clocks and elevation scale. Gaps mark missing returns.}
\label{fig:f4}
\end{figure}

\begin{figure}[pos=htbp]
\centering
\includegraphics[width=\linewidth]{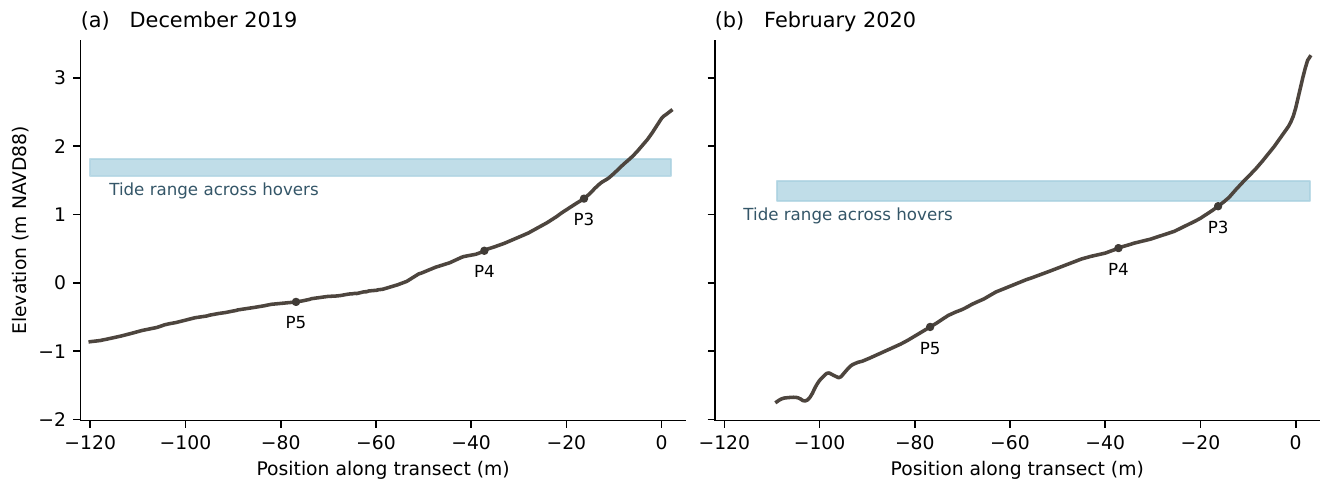}
\caption{Survey profiles used for December 2019 and February 2020, over the full horizontal extent digitised from Fig.~1 of Fiedler et al. The transect coordinate increases towards shore. Dots locate P5, P4 and P3 on the bed. The blue band spans the lowest and highest verified tide levels matched to the retained hover midpoints on each date. Subtracting the bed elevation at P3 from each tide level gives the depths in the main text.}
\label{fig:profiles}
\end{figure}

Figs.~\ref{fig:f4}--\ref{fig:profiles} show a matched elevation record and the two survey profiles used to estimate local depth.

\noindent\textbf{Data.} Lidar and pressure measurements are from \href{https://doi.org/10.6075/J04F1P9V}{Fiedler et al., SCaRP, UC San Diego Library (CC BY 4.0)}. The survey profiles were digitised from the \href{https://doi.org/10.1175/JTECH-D-21-0027.1}{field study}. Water levels come from \href{https://tidesandcurrents.noaa.gov/stationhome.html?id=9410230}{NOAA station 9410230 at La Jolla}. The space and time plots in Fig.~\ref{fig:torrey-lidar} use D1 from release V2 and F2 from V1. For each instrument we verified all 1800 displayed samples against V2 in the archived station neighbourhoods (121 spatial rows on D1 and 60 on F2). Elsewhere the F2 elevation grid is from V1. The pressure scores use V2 throughout.

\subsection{Radar errors across training suites}
The original radar comparison used peak periods, a common signed roller budget and training suite 17. Duck storm dates and the three original models were fixed before their evaluation. The polynomial comparisons, hourly block analysis and crossed survey comparison were added retrospectively. All coefficients were frozen before field replay. Table~\ref{tab:radarcontrols} gives equal weight to the eligible hours within each storm.

\begin{table}[pos=htbp]\centering\small
\caption{Landward radar MAE (kW/m). BJ uses a fixed index, scalar a constant multiplier, and smooth three fitted coefficients. Neural and both polynomials each use 13 coefficients. The prescribed varying index uses no fitted coefficients in these simulations. Bold marks the lowest unrounded MAE in each row.}
\label{tab:radarcontrols}
\medskip
\begin{tabular}{@{}lrrrrrrrr@{}}
\hline
Storm & Suite & BJ & Scalar & Smooth & Neural & Additive & Interaction & Varying index\\
\hline
Sylt & 17 & 2.181 & 2.596 & 1.368 & \textbf{1.214} & 1.237 & 1.215 & 2.332\\
 & 37 & 2.181 & 2.471 & 1.338 & 1.198 & 1.190 & \textbf{1.190} & 2.332\\
 & 73 & 2.181 & 2.536 & 1.371 & 1.248 & 1.250 & \textbf{1.235} & 2.332\\
October & 17 & 2.438 & 2.888 & 2.036 & 1.919 & 1.974 & 1.919 & \textbf{1.022}\\
 & 37 & 2.438 & 2.773 & 1.972 & 2.033 & 1.961 & 2.064 & \textbf{1.022}\\
 & 73 & 2.438 & 2.837 & 2.077 & 2.132 & 2.048 & 2.068 & \textbf{1.022}\\
November & 17 & 3.941 & 5.070 & 3.307 & 3.182 & 3.213 & 3.193 & \textbf{2.047}\\
 & 37 & 3.941 & 4.721 & 3.232 & 3.202 & 3.184 & 3.240 & \textbf{2.047}\\
 & 73 & 3.941 & 4.900 & 3.347 & 3.322 & 3.293 & 3.323 & \textbf{2.047}\\
\hline\end{tabular}\end{table}

Each suite has 72 synthetic training profiles and 24 validation profiles. The network and both polynomials use the same two normalised inputs, positive output range and solver. The additive polynomial has one intercept and six Chebyshev terms in each compressed input \(u_i=z_i/\sqrt{1+z_i^2}\). The second polynomial retains terms of degrees one through four in each input and adds \(T_i(u_1)T_j(u_2)\) for \(i,j\in\{1,2\}\), where \(T_i\) is the Chebyshev polynomial of the first kind. The highest univariate degree falls from six to four when the cross terms enter. The difference between the two fits therefore combines the effects of these two changes. Both polynomials started at zero. Each network used one initialisation per suite. We used the same two candidate penalties and selected each fit by its validation height error. Penalising the coefficients in different bases does not impose the same smoothness on the fitted functions. The generator uses an additive perturbation.

For hourly sampling sensitivity we resampled occupied UTC blocks with replacement 20,000 times per storm and contrast. All hours in a selected block keep their paired predictions. The estimator divides the sum of paired differences by the number of hours drawn. For suite 17 the 12\,h percentile intervals for the network minus the smooth model were $[-0.310,-0.023]$ at Sylt, $[-0.207,-0.041]$ at Duck in October and $[-0.186,-0.066]$ at Duck in November (kW/m). Against the additive polynomial the intervals were $[-0.067,0.019]$, $[-0.106,-0.003]$ and $[-0.068,0.002]$. Against the polynomial with interactions they were $[-0.0105,0.0098]$, $[-0.0067,0.0063]$ and $[-0.0245,0.0017]$. We repeated the resampling with blocks of 6 and 24\,h for each suite. As a check on where the blocks started, we shifted the 12\,h boundaries in hourly steps and drew 30,000 samples at each of the 12 offsets. For suite 17, the interval for the network minus the polynomial with interactions included zero at every offset in each storm. In a separate sensitivity check we omitted one occupied UTC day at a time. For suite 17 the network retained the lower MAE after each omission at Sylt and at Duck in November (six occupied days each). The order changed for one of three omissions at Duck in October. These checks vary the hours contributing to the storm average while holding the fitted models fixed.

\clearpage
\subsection{Pressure errors under two boundary conditions}
\begin{table}[pos=htbp]\centering\small
\caption{Absolute error in the P4 to P3 pressure flux drop (kW/m), with suite 17. Each pair of boundary comparisons uses the same accepted windows, endpoint flux target and nominal surveyed depths. Bold marks the lowest value before rounding.}
\label{tab:pressurecontrols}\medskip
\setlength{\tabcolsep}{3pt}\begin{tabular}{@{}lllrrrrrrr@{}}\hline
Boundary & Period & Flight & BJ & Scalar & Smooth & Neural & Additive & Interaction & Varying index\\\hline
P5 & $T_p$ & D1 & \textbf{0.021} & 0.287 & 0.558 & 0.562 & 0.540 & 0.559 & 0.348\\
 &  & D3 & \textbf{0.045} & 0.189 & 0.425 & 0.422 & 0.402 & 0.421 & 0.271\\
 &  & D4 & \textbf{0.023} & 0.173 & 0.369 & 0.365 & 0.348 & 0.365 & 0.244\\
 &  & F2 & 0.359 & 0.148 & 0.125 & 0.111 & 0.094 & 0.108 & \textbf{0.052}\\
 &  & F3 & 0.383 & 0.127 & 0.117 & 0.099 & 0.085 & 0.100 & \textbf{0.050}\\
 &  & F4 & 0.233 & \textbf{0.008} & 0.200 & 0.180 & 0.171 & 0.185 & 0.144\\
\hline
 & $T_{m01}$ & D1 & \textbf{0.118} & 0.124 & 0.407 & 0.421 & 0.400 & 0.419 & 0.303\\
 &  & D3 & 0.211 & \textbf{0.005} & 0.252 & 0.258 & 0.240 & 0.258 & 0.200\\
 &  & D4 & 0.170 & \textbf{0.010} & 0.228 & 0.229 & 0.215 & 0.231 & 0.176\\
 &  & F2 & 0.347 & 0.362 & 0.182 & 0.194 & 0.199 & 0.193 & \textbf{0.022}\\
 &  & F3 & 0.359 & 0.388 & 0.208 & 0.226 & 0.229 & 0.223 & \textbf{0.008}\\
 &  & F4 & 0.235 & 0.268 & \textbf{0.072} & 0.089 & 0.089 & 0.084 & 0.096\\
\hline
P4 & $T_p$ & D1 & 0.560 & 0.722 & 0.848 & 0.834 & 0.842 & 0.831 & \textbf{0.410}\\
 &  & D3 & 0.464 & 0.584 & 0.678 & 0.666 & 0.671 & 0.664 & \textbf{0.373}\\
 &  & D4 & 0.378 & 0.482 & 0.565 & 0.555 & 0.557 & 0.553 & \textbf{0.316}\\
 &  & F2 & 0.223 & 0.310 & 0.382 & 0.373 & 0.376 & 0.372 & \textbf{0.137}\\
 &  & F3 & 0.194 & 0.268 & 0.329 & 0.322 & 0.324 & 0.320 & \textbf{0.128}\\
 &  & F4 & 0.187 & 0.265 & 0.331 & 0.325 & 0.325 & 0.325 & \textbf{0.153}\\
\hline
 & $T_{m01}$ & D1 & 0.439 & 0.624 & 0.766 & 0.758 & 0.768 & 0.754 & \textbf{0.244}\\
 &  & D3 & 0.334 & 0.483 & 0.598 & 0.591 & 0.598 & 0.588 & \textbf{0.207}\\
 &  & D4 & 0.265 & 0.395 & 0.497 & 0.490 & 0.495 & 0.488 & \textbf{0.175}\\
 &  & F2 & 0.092 & 0.188 & 0.266 & 0.268 & 0.273 & 0.265 & \textbf{0.018}\\
 &  & F3 & 0.081 & 0.163 & 0.234 & 0.234 & 0.238 & 0.232 & \textbf{0.002}\\
 &  & F4 & 0.067 & 0.153 & 0.233 & 0.233 & 0.235 & 0.231 & \textbf{0.008}\\
\hline
\end{tabular}\end{table}

For the shared endpoint sensitivity we multiplied the P4 pressure elevation fluctuations by 0.95, 0.98, 1.00, 1.02 or 1.05. With depth and spectral shape fixed, the observed P4 flux scales with the square of this gain. The boundary height also scales with the gain when P4 supplies it. P5 forcing and the observed P3 flux remain fixed. Signed endpoint residuals are model minus observation. Subtracting the P3 residual from the P4 residual gives the signed reach error for every perturbation. Both residuals were retained before subtraction.

\clearpage
\subsection{Period and survey sensitivity at Duck}
\begin{table}[pos=htbp]\centering\small
\caption{Lowest MAE (kW/m) among fixed BJ (BJ), the smooth correction (S) and the neural correction (N) for suite 17. In the radar comparison, times and observed losses are identical across columns. The last column uses the later survey and the peak period. In the pressure comparison, each cell shows which survey was used for the forecast and for the flux reconstructed from measured heights. Dates refer to 24 October (early) and 12 November (late) 2021.}
\label{tab:surveys}\medskip
\begin{tabular}{llrlll}\hline
Storm & Radar reach & Hours & Peak, early & Mean, early & Peak, late\\\hline
October & seaward & 69 & BJ 2.667 & N 2.255 & N 2.297\\
October & landward & 69 & N 1.919 & N 1.045 & BJ 1.033\\
November & seaward & 91 & N 2.183 & S 1.141 & N 3.327\\
November & landward & 91 & N 3.182 & N 1.237 & S 1.076\\
\hline\end{tabular}

\medskip
\begin{tabular}{lrllll}\hline
Storm & Pressure hours & Early/early & Late/early & Early/late & Late/late\\\hline
October & 60 & BJ 2.584 & BJ 1.744 & BJ 0.948 & BJ 0.746\\
November & 67 & BJ 2.277 & BJ 1.696 & BJ 1.413 & N 1.318\\
\hline\end{tabular}\end{table}

The northern pressure gauges and southern radar transect sample different stretches of coast. Absolute errors in the upper and lower panels therefore refer to different targets. Changing the survey in the radar calculation alters propagation alone. In the pressure calculation it also changes the depth used to convert a measured height into energy flux, unless the target survey is held fixed.

\clearpage

\bibliographystyle{TP-IEEEtran}
\bibliography{review,coastal,learning}
\end{document}